%% file: main.tex
\documentclass{article}
\usepackage{geometry}
\usepackage{graphicx} % Required for inserting images
\usepackage{subcaption}

\usepackage{amsmath}
\usepackage{amsthm}
\usepackage{bm}
\usepackage{hyperref}
\usepackage{amssymb}
\usepackage{mathtools} % includes \coloneqq
\usepackage{yhmath} %makes really wide hat
\usepackage{stmaryrd}
\usepackage{xcolor}
\usepackage{relsize}
\usepackage{algorithm}
\usepackage{algpseudocode} % loads algorithmicx
\usepackage[pagewise]{lineno}%\linenumbers % line numbers for review drafts; remove for the final JCP submission
\usepackage{url} 

\newcommand{\keywords}[1]{\par\medskip\noindent\textbf{Keywords:} #1}
\newcommand{\eddington}{{\cal E}}

\newcommand{\bE}{\mathbf{E}}
\newcommand{\bF}{\mathbf{F}}
\newcommand{\bT}{\mathbf{T}}
\newtheorem{remark}{Remark}
\newtheorem{thm}{Theorem}
\newtheorem{lem}{Lemma}

\title{A novel conditional formulation of thermal radiative transfer: a conservative and asymptotic-preserving scheme}
\date{\today}

\author{Andr\'es Galindo-Olarte\thanks{Department of Mathematics, Southern Methodist University, Dallas, TX 75275, USA
}
\and Joshua Burby\thanks{Department of Physics and Institute for Fusion Studies, The University of Texas at Austin, Austin, TX 78712, USA
}
\and Irene M.\ Gamba\thanks{Department of Mathematics and Oden Institute for Computational Engineering and Sciences, The University of Texas at Austin, Austin, TX 78712, USA
}
\and Ben S.\ Southworth\thanks{Theoretical Division, Los Alamos National Laboratory, Los Alamos, NM 87545, USA
}
\and William Taitano\thanks{Theoretical Division, Los Alamos National Laboratory, Los Alamos, NM 87545, USA
}
}

\begin{document}

\maketitle

%=================================================================================
%=              Abstract
%=================================================================================
\begin{abstract}
    \noindent We present a conditional formulation of the one-dimensional gray thermal radiative transfer equations that moves the diffusion asymptotics and the stiff material--radiation energy exchange out of the kinetic equation and into the accompanying moment equations. Extending a conditional formulation previously developed for the Vlasov--Amp\`ere system \cite{taitano2026novel}, we express the radiation intensity through a conditional radiation intensity whose zeroth and first angular moments are fixed at one and zero, so that the radiation energy density and flux are evolved only by the moment equations. The resulting system for the conditional radiation intensity, radiation energy density, radiation flux, and material temperature is scaled so that it recovers the nonlinear equilibrium diffusion limit, with the Eddington factor that closes the moment equations computed directly from the conditional radiation intensity. We discretize the conditional radiation intensity with a semi-Lagrangian method and the moment--temperature system with a staggered finite-difference scheme, and show that the resulting scheme conserves total energy discretely and is diffusion asymptotic preserving. Numerical tests verify the convergence of the scheme on a free-streaming problem and its asymptotic-preserving behavior; for an optically thick Marshak wave, the conditional solution converges to the nonlinear diffusion solution in the diffusion limit and tracks the diffusion front over time.
\end{abstract}
%==================================================================================

\keywords{Thermal radiative transfer; conditional formulation, asymptotic-preserving; semi-Lagrangian; energy conservation; Marshak wave}
%==================================================================================
\input{Sections/sec_introduction.tex}
\input{Sections/sec_1dgray}
\input{Sections/sec_conditional}
\input{Sections/sec_numerical_method.tex}

\input{Sections/sec_experiments.tex}

\input{Sections/sec_conclusion.tex}
\input{Sections/sec_acknowledgments}
%===============================
\input{Sections/appendix.tex}

\bibliographystyle{plain}
\bibliography{refs}
\end{document}

%% file: Sections/sec_introduction.tex
\section{Introduction}
\label{sec:introduction}

Thermal radiative transfer (TRT) describes the exchange of energy between thermal radiation and the material through which it propagates. It is a central component of models in high-energy-density physics, inertial confinement fusion, and astrophysics, where temperatures are high enough that radiation is the dominant mechanism of energy transport. In these regimes the radiation intensity is coupled to the material temperature through absorption and emission. This coupling is nonlinear in the temperature, both through the opacity and through the $T^4$ emission source. The resulting system is kinetic in the radiation, posed in a phase space of position and angle (and, in general, frequency), and strongly nonlinear in its coupling to the material energy.

Two features make TRT difficult to simulate. The first is its multiscale character. In optically thick material the photon mean free path is small compared with the length scales of interest, and absorption and emission act on time scales much shorter than those of interest. Under the corresponding diffusive scaling, the radiation relaxes to equilibrium with the material and, away from boundary layers, the material temperature evolves according to a nonlinear diffusion equation~\cite{larsen1983asymptotic,pomraning2005equations, larsen1974asymptotic}.
 
Resolving the mean free path and the collision time is impractical in such problems, so the stiff exchange terms must be treated implicitly, and the discretization must remain consistent with the diffusion limit when these scales are not resolved by the mesh. Schemes with this property are called asymptotic preserving (AP). Standard spatial discretizations of the transport equation can lack it and give inaccurate solutions in thick regions even when they are stable. The second is conservation. The scheme should conserve the total energy, radiation plus material, at the discrete level, since conservation errors accumulate over long simulations and can misplace radiation fronts.  Achieving conservation, asymptotic preservation, and robustness simultaneously is the central difficulty this paper addresses.

Many AP schemes for kinetic equations in the diffusion limit rest on a decomposition of the unknown that isolates the stiff dynamics. In the micro--macro approach~\cite{mohammed2008}, the distribution is split into an equilibrium part and a non-equilibrium part with zero angular average, and a projection technique is used to derive coupled equations for the two parts; the resulting scheme is proven to be AP. Even--odd parity formulations~\cite{Jin2000} split the distribution into its even and odd parts in angle and evolve a system for them, and the asymptotic-induced scheme of~\cite{klar1998asymptotic} uses an expansion of the form $f=f_0+\epsilon f_1$. A second family of methods couples the transport equation to a low-order system for its angular moments. In variable Eddington factor (VEF) ( quasi-diffusion methods) \cite{gol1964quasi}, and in the broader class of high-order/low-order (HOLO) methods, a high-order transport solve supplies a closure, such as the Eddington factor, to a low-order moment system that is coupled to the material energy equation, and conservation and the diffusion limit are enforced in the low-order system~\cite{park2012consistent,southworth2024one,olivier2026efficientnonlinearsecondmoment}. Because the high-order equation still evolves the full intensity, its discrete moments and the low-order moments are two separate approximations of the same quantities, which must be reconciled, for example by consistency terms~\cite{park2012consistent}. 

% In other words, the conditional distribution and moments are separate state variables, and the original Boltzmann dynamics are recovered when the two subsystems are evolved together.

In this work we take a different route, based on the conditional formulation introduced in~\cite{taitano2026novel} for the Vlasov--Amp\`ere system, which separates the evolution of the conserved moments of a distribution from the evolution of its shape. For one-dimensional gray TRT, we introduce the \emph{conditional radiation intensity}
\begin{equation*}
    \rho(z,\mu,t)=\frac{I(z,\mu,t)-\frac{3}{2}\mu F(z,t)}{E_r(z,t)},\qquad
    E_r=\int_{-1}^{1}I\,d\mu,\quad F=\int_{-1}^{1}\mu I\,d\mu,
\end{equation*}
where $E_r$ and $F$ are the radiation energy density and radiation flux. By construction,
\begin{equation*}
    \int_{-1}^{1}\rho\,d\mu=1,\qquad \int_{-1}^{1}\mu\rho\,d\mu=0
\end{equation*}
for all $z$ and $t$, and the Eddington factor is given exactly by $\eddington=\int_{-1}^{1}\mu^2 I\,d\mu\big/E_r=\int_{-1}^{1}\mu^2\rho\,d\mu$. Unlike the micro--macro decomposition, the transformation is multiplicative rather than additive, and it removes both the zeroth and the first angular moments from the kinetic unknown, so that $\rho$ carries only information about the angular shape of the intensity. Consequently, $E_r$ and $F$ are no longer evolved by the kinetic equation. They are evolved, together with the material temperature, by a moment--temperature system that is closed by the Eddington factor computed from $\rho$; in turn, $E_r$, $F$ and $T$ enter the equation for $\rho$ as coefficients. The coupled system for $(\rho,E_r,F,T)$ is equivalent to the original TRT equations. Structurally, this resembles a VEF method, but there is only one set of moments: $\rho$ has no energy density or flux of its own, so no discrepancy can arise between high-order and low-order moments. The price is that the two constraints on $\rho$ are not automatically preserved by a discretization and must be enforced in time namely $\int_{-1}^1\rho\,d\mu=1$ and $\int_{-1}^1\mu\rho\,d\mu=0$.

The main consequence of this reformulation is that conservation and the AP property become properties of the moment--temperature subsystem alone. Total energy conservation follows from the discretization of the moment--temperature system, independently of the Eddington factor, and the diffusion limit is recovered because the conditional radiation intensity relaxes to the isotropic state $\rho=1/2$, for which $\eddington=1/3$. The discretization of $\rho$ can therefore focus on preserving its constraints and on remaining well defined at steep fronts. Limiters and projections applied to $\rho$ do not compromise conservation or the AP property.

Our contributions are as follows.
\begin{itemize}
    \item We derive the conditional formulation of the one-dimensional gray TRT equations under the diffusive scaling and show that it recovers the nonlinear equilibrium diffusion limit.
    \item We discretize the moment--temperature system on a staggered mesh with backward Euler in time, and solve the resulting nonlinear system with a Newton-type iteration based on a Schur complement for the radiation energy density and pointwise nonlinear elimination of the temperature.
    \item We discretize the conditional radiation intensity with a semi-Lagrangian method, with implicit treatment of the source terms, a limited gradient of $E_r$ that keeps the update well defined, and an $L^2$ projection that enforces the discrete constraints on $\rho$ exactly. 
    
    \item We prove that the fully discrete scheme conserves total energy and is AP: as $\epsilon\to0$, the conditional radiation intensity tends to $1/2$, the Eddington factor tends to $1/3$, and the scheme reduces to a backward-Euler, cell-centered finite-volume discretization of the nonlinear diffusion equation.
    \item We formulate Marshak and reflecting boundary conditions for the conditional system that are consistent with those of the original problem, using a double-Gauss angular quadrature to compute the half-range moments they require.
    \item We verify the convergence of the scheme on a free-streaming problem and its AP behavior, and show that for an optically thick Marshak wave the conditional solution converges to the nonlinear diffusion solution and tracks the diffusion front over time. We present further numerical experiments to test the robustness of our solver.
    % \item \AGO{Something that has to be said is that introducing $\rho$ brings new complexities, like the limiting procedure on $\partial_z E_r$. On the other hand, the invariant preservation technique is pretty simple and computationaly cheap, this is also to the fact that unlike the Vlasov-Ampere conditional model we do not care about positivity in $\rho$.} 
    % \WTT{I wont' bring up the need for limiting $E_r$ as additional complexity per-se. Similar framework like HOLO also requires solve of moment system and in theory also requires limiters if they want to be robust.}
\end{itemize}

The rest of the paper is organized as follows. Section~\ref{sec:1d_gray_rad_transport} reviews the one-dimensional gray TRT equations, their diffusive scaling, and the diffusion limit. Section~\ref{sec:conditional} introduces the conditional formulation and shows how the diffusion limit is recovered. Section~\ref{sec:numerical_methods} presents the numerical method and proves discrete energy conservation and the AP property. Section~\ref{sec:num_experiments} reports the numerical results, and Section~\ref{sec:conclusion} gives concluding remarks.
% NOTE: check that the labels sec:experiments and sec:conclusion match those in sec_experiments.tex and sec_conclusion.tex.

%% file: Sections/sec_1dgray.tex
\section{1D gray radiation transport equation and the diffusion limit}
\label{sec:1d_gray_rad_transport}
We neglect hydrodynamic motion, heat conduction, and scattering. The thermal radiative transfer equations then consist of a transport equation for the specific radiation intensity, coupled to an energy balance equation for the material~\cite{fu2022asymptotic}:
\begin{align}
    \label{eq:full_rad_transport}
    \frac{1}{c} \frac{\partial \mathfrak{I}}{\partial t} + \vec{\Omega} \cdot \nabla_{\vec{x}} \mathfrak{I}&= \sigma_\nu \left( \frac{P(\nu; T)}{4\pi} - \mathfrak{I}\right),\\
    \label{eq:full_mat_ener_eqn}
    C_v \frac{\partial T}{\partial t} &= \int_0^\infty\!\!\int_{\mathbb{S}^2} \sigma_\nu \left( \mathfrak{I} - \frac{P(\nu; T)}{4\pi} \right) d\vec{\Omega}\, d\nu .
\end{align}
Here $\mathfrak{I} = \mathfrak{I}\left( \vec{x},\vec{\Omega},\nu, t\right)$ is the radiation intensity at spatial position $\vec{x}\in{\mathbb R}^3$, direction $\vec{\Omega}\in{\mathbb S}^2$, photon frequency $\nu\in {\mathbb R}_+$, and time $t \in {\mathbb R}_+$, and $c$ is the speed of light. The material temperature $T=T(\vec{x},t)$ enters the system through the opacity $\sigma_\nu=\sigma\left(\vec{x},\nu;T\right)$ and through the Planck function $P\left( \nu; T \right)$, normalized so that $\int_0^\infty P(\nu;T)\,d\nu = acT^4$, where $a$ is the radiation constant. $C_v$ is the volumetric heat capacity of the material.

We restrict our attention to the gray approximation in one-dimensional planar geometry (see~\cite{MCCLARREN20087561} for the full derivation). Integrating Eqs.~\eqref{eq:full_rad_transport}--\eqref{eq:full_mat_ener_eqn} over frequency under the assumption that the spectrum is Planckian at the material temperature yields a single gray (Planck-mean) opacity $\sigma$. Integrating over the azimuthal angle then gives
\begin{align}
    \frac{1}{c}\frac{\partial I}{\partial t} + \mu \frac{\partial  I}{\partial z} &= \sigma  \left( \frac{acT^4}{2} - I \right),    \label{eq:1d_grey_rad_transport}\\
    % Material energy equation
    C_v \frac{\partial T}{\partial t} &= \sigma c \left(\frac{1}{c}\int_{-1}^{1} I\,d\mu- aT^4 \right), \label{eq:mat_ener_eqn_dim}
\end{align}
where $I(z,\mu,t)$ is the specific intensity of radiation, $z\in [0,L]$, $\mu=\cos\theta\in [-1,1]$ is the direction cosine of the angle $\theta\in[0,\pi]$ between the photon direction and the $z$-axis, $T(z,t)$ is the material temperature, and $\sigma=\sigma(z,T)$ is the gray opacity.

We define the inner product in angle space as
\begin{equation}
    \langle f, g\rangle_{\mu}=\int_{-1}^{1}f(\mu)g(\mu)\,d\mu,
\end{equation}
and the first two moments of $I$ as
\begin{equation}
    \label{eq:rad_ener_dens}
    E_r\left(z,t\right)=\frac{\left< 1, I \right>_{\mu}}{c}
\end{equation}
 and
\begin{equation}
    \label{eq:rad_flux}
    F\left(z,t\right) = \left< \mu, I \right>_{\mu}.
\end{equation}
$E_r$ is the \emph{radiation energy density} and $F$ is the \emph{radiation flux}.

We now non-dimensionalize the 1D gray radiation transport equation using a reference temperature $T^*$, with reference energy density $E^*_r = a\left(T^*\right)^4$ and reference intensity $I^* = cE^*_r$; a reference length $L^*$; and a reference time $\tau^*$:
\begin{equation}
    \label{eq:rad_trans_hat}
    \frac{cE^*_r}{c\tau^*}\frac{\partial \widehat{I}}{\partial \widehat{t}} + \mu\frac{\partial\widehat{I}}{\partial\widehat{z}}\frac{cE^*_r}{L^*} = \frac{\widehat{\sigma} cE^*_r}{\lambda^*}\left(\frac{\widehat{T}^4}{2} - \widehat{I} \right).
\end{equation}
Here, the hat denotes normalized quantities, $1/\lambda^*$ is the opacity evaluated at the reference temperature, and $\lambda^*$ is therefore the reference mean free path. For brevity, we drop the hat from here on. Defining a reference speed $u^* = L^*/\tau^*$, we can write the scaled transport equation as
\begin{equation}
    \label{eq:rad_trans_scaled_general}
    \frac{u^*}{c}\frac{\lambda^*}{L^*}\frac{\partial I}{\partial t} + \frac{\lambda^*}{L^*}\mu\frac{\partial I}{\partial z}=\sigma\left(\frac{T^4}{2} - I \right).
\end{equation}
We choose the reference quantities such that $\epsilon = u^*/c = \lambda^*/L^*$. This corresponds to the diffusive time scale $\tau^* = L^{*2}/(c\lambda^*)$, and yields
\begin{align}
   \quad \epsilon^2\frac{\partial I}{\partial t} + \epsilon\mu\frac{\partial I}{\partial z}=\sigma\left(\frac{T^4}{2} - I \right),    \label{eq:normalized_1d_rad_trans}
\\
     \quad \epsilon^2 C_v \frac{\partial T}{\partial t} = \sigma\left(E_r - T^4\right), \label{eq:scaled_mat_ener_eqn}
\end{align}
where, in \eqref{eq:scaled_mat_ener_eqn}, $C_v$ denotes the normalized heat capacity $C_v T^*/E^*_r = C_v/\left(a (T^*)^3\right)$. In this scaling, $E_r=\langle1,I\rangle_{\mu}$ and $F=\langle\mu,I\rangle_{\mu}$.

It is well known that in the \emph{diffusion limit} $\epsilon\to 0$, provided $\sigma$ is bounded away from zero and the initial data are well prepared, the system above converges away from boundary layers to the nonlinear diffusion equation~\cite{pomraning2005equations}
\begin{equation}
 \frac{\partial}{\partial t}(T^4+C_vT)- \frac{\partial}{\partial z}\left(\frac{1}{3\sigma}\frac{\partial}{\partial z}( T^4)\right)=0. \label{eq:non_linear_diffusion}
\end{equation}
In Section~\ref{sec:conditional} we show how this limit is recovered in the conditional formulation.

%% file: Sections/sec_conditional.tex
%==============================================================================
%
%   Section: Conditional formulation
%
%==============================================================================
\section{Conditional formulation of thermal radiative transfer}
\label{sec:conditional}

We reformulate the kinetic equation in terms of a conditional radiation intensity,
\begin{equation}
    \label{eq:conditional_rad_intens}
    \rho\left(z,\mu,t\right) = \frac{I - \frac{3}{2} \mu F}{E_r}.
\end{equation}
The factor $3/2=\langle\mu,\mu\rangle_\mu^{-1}$ ensures $\langle\mu,\rho\rangle_\mu=0$; that is, $\rho$ is $I/E_r$ with its linearly anisotropic ($P_1$) component removed. We use the term conditional radiation intensity by analogy with~\cite{taitano2026novel}. Unlike $I$, $\rho$ is not necessarily non-negative, since the flux correction $\frac{3}{2}\mu F/E_r$ can exceed $I/E_r$ in strongly anisotropic regimes. We assume $E_r>0$ throughout.

To obtain a transport equation for $\rho$, we substitute $I=E_r\rho+\frac{3}{2}\mu F$ into \eqref{eq:normalized_1d_rad_trans} to obtain
\begin{equation}
\epsilon^2\frac{\partial }{\partial t}\left[E_r\rho+\frac{3}{2}\mu F\right]+\epsilon\mu\frac{\partial }{\partial z}\left[E_r\rho+\frac{3}{2}\mu F\right]=\sigma\left(\frac{T^4}{2}-\left[E_r\rho+\frac{3}{2}\mu F\right]\right).
\end{equation}
Expanding all the terms and reorganizing the derivatives, we arrive at
\begin{equation}
    E_r\left[\epsilon^2\frac{\partial\rho}{\partial t}+\epsilon\mu\frac{\partial \rho}{\partial z}\right]=\frac{\sigma T^4}{2}-\rho\underbrace{\left(\epsilon^2\frac{\partial E_r}{\partial t}+\sigma E_r\right)}_{\mathcal{A}}-\epsilon\mu\rho\frac{\partial E_r}{\partial z}-\frac{3\mu}{2}\underbrace{\left(\epsilon^2\frac{\partial F}{\partial t}+\sigma F\right)}_{\mathcal{B}}-\frac{3\epsilon\mu^2}{2}\frac{\partial F}{\partial z}.\label{eq:deriving_rho_I}
\end{equation}
% For a detailed derivation of the conditional formulation of the kinetic equation, we refer the reader to Appendix~\ref{sec:appendix_derivation}.

Taking the zeroth and first moments of \eqref{eq:normalized_1d_rad_trans}, we arrive at the \emph{radiation energy equation}
\begin{equation}
    \epsilon^2\frac{\partial E_r}{\partial t}+\epsilon\frac{\partial F}{\partial z}= \sigma\left(T^4-E_r\right)
\end{equation}
and the \emph{radiation flux equation}
\begin{equation}
    \epsilon^2\frac{\partial F}{\partial t} + \epsilon\frac{\partial }{\partial z} \left(\eddington E_r \right) = -\sigma F,
\end{equation}
respectively, where
\begin{equation}
    \eddington=\langle \mu^2,\rho\rangle_{\mu}
\end{equation}
is the \emph{Eddington factor}.

Using the radiation energy and radiation flux equations in \eqref{eq:deriving_rho_I}, we obtain
\begin{equation}
    \mathcal{A}=-\epsilon\frac{\partial F}{\partial z}+\sigma T^4,
\end{equation}
\begin{equation}
    \mathcal{B}=-\epsilon\frac{\partial\left(\eddington E_r\right)}{\partial z},
\end{equation}
which transform equation \eqref{eq:deriving_rho_I} into
\begin{equation}
    E_r\left[\epsilon^2\frac{\partial\rho}{\partial t}+\epsilon\mu\frac{\partial \rho}{\partial z}\right]=\frac{\sigma T^4}{2}-\rho\left(-\epsilon\frac{\partial F}{\partial z}+\sigma T^4\right)-\epsilon\mu\rho\frac{\partial E_r}{\partial z}-\frac{3\mu}{2}\left(-\epsilon\frac{\partial (\eddington E_r)}{\partial z}\right)-\frac{3\epsilon\mu^2}{2}\frac{\partial F}{\partial z}.\label{eq:deriving_rho_II}
\end{equation}

Dividing by $E_r$ and collecting terms, we arrive at
\begin{equation}
    \epsilon^2\frac{\partial \rho}{\partial t} + \epsilon\mu \frac{\partial \rho}{\partial z}=
    E_r^{-1}\left[\sigma T^4 \left(\frac{1}{2}-\rho\right) + \epsilon\rho \left(\frac{\partial F}{\partial z} -\mu
    \frac{\partial E_r}{\partial z}  \right)+\frac{3}{2}\epsilon\mu \left(\frac{\partial}{\partial z}
    \left(\eddington E_r \right)-\mu \frac{\partial F}{\partial z}\right)\right].\label{eq:deriving_rho_III}
\end{equation}

It follows from the definition of $\rho$ that its first two moments are pointwise invariants,
\begin{equation}
\langle \bm{\phi}(\mu), \rho\rangle_{\mu}=\begin{pmatrix}1\\0\end{pmatrix}\quad\forall\,(z,t),\qquad\text{with } \bm{\phi}(\mu)=(1,\mu)^{\top},\label{eq:invariance_preservation}
\end{equation}
so that
\begin{equation}
\frac{\partial}{\partial t}\langle\bm{\phi},\rho\rangle_{\mu}=\bm{0}.
\label{eq:invariant_derivative}
\end{equation}

%\AGO{What follows is pretty important} 
Conversely, we cannot obtain \eqref{eq:invariant_derivative} from the conditional equation directly, taking the zeroth and first moments of Eq.~\eqref{eq:deriving_rho_III} gives
\begin{align}
    \epsilon^2\frac{\partial}{\partial t}\langle\mu,\rho\rangle_\mu &= -\frac{\mathcal{A}}{E_r}\langle\mu,\rho\rangle_\mu,\\
    \epsilon^2\frac{\partial}{\partial t}\left(\langle1,\rho\rangle_\mu-1\right) &= -\frac{\mathcal{A}}{E_r}\left(\langle1,\rho\rangle_\mu-1\right) - \frac{\epsilon}{E_r}\frac{\partial}{\partial z}\left(E_r\langle\mu,\rho\rangle_\mu\right),
\end{align}
with $\mathcal{A}=\epsilon^2\partial_t E_r+\sigma E_r$. Hence the constraint set \eqref{eq:invariance_preservation} is invariant under the evolution of $\rho$. The equation itself does not remove errors in the invariants, however, so they must be controlled at the discrete level (Section~\ref{sec:invariance_rho}).  
\begin{remark}
    Equations \eqref{eq:invariance_preservation}--\eqref{eq:invariant_derivative} imply that $\rho$ carries no information about $(E_r,F)$: the radiation energy density and flux must be evolved by their own moment equations. This separates the evolution of the moments from that of the angular shape.
\end{remark}
\subsection{The conditional system}
Summarizing the results of the previous section, we obtain the following system of equations:
\begin{align}
    \epsilon^2\frac{\partial \rho}{\partial t} + \epsilon\mu \frac{\partial \rho}{\partial z} &=
    E_r^{-1}\Big[\sigma T^4 \left(\frac{1}{2}-\rho\right) + \epsilon\rho \left(\frac{\partial F}{\partial z} -\mu
    \frac{\partial E_r}{\partial z}  \right) \nonumber\\
    &\qquad\qquad +\frac{3}{2}\epsilon\mu \left(\frac{\partial}{\partial z}
    \left(\eddington E_r \right)-\mu \frac{\partial F}{\partial z} \right)\Big],\label{eq:cond_rad_transport_eqn}  \\
    %%%
    \epsilon^2\frac{\partial E_r}{\partial t} + \epsilon\frac{\partial F}{\partial z} &= \sigma \left( T^4 - E_r \right), \label{eq:rad_ener_eqn} \\
    %%%
    \epsilon^2\frac{\partial F}{\partial t} + \epsilon\frac{\partial}{\partial z}\left(\eddington E_r \right) &= -\sigma F,\label{eq:rad_flux_eqn} \\
    %%%
    \epsilon^2 C_v \frac{\partial T}{\partial t} &= \sigma\left(E_r - T^4\right),\label{eq:mat_ener_eqn}
\end{align}
with the constraint
\begin{equation}
        \langle \bm{\phi}(\mu), \rho\rangle_{\mu}=\begin{pmatrix}1\\0\end{pmatrix}\quad\forall\,(z,t).\label{eq:invariant_preservation_constrain}
\end{equation}
Together these constitute our new dynamical system for the state variables $\left\{ \rho, E_r, F, T \right\}$. In this formulation, the diffusion asymptotics and the material--radiation energy exchange are carried entirely by Eqs.~\eqref{eq:rad_ener_eqn}--\eqref{eq:mat_ener_eqn}. The stiffness remaining in Eq.~\eqref{eq:cond_rad_transport_eqn} is a local relaxation of $\rho$ toward the isotropic state $1/2$, and its angular moments are fixed by \eqref{eq:invariant_preservation_constrain}. %Closure is provided self-consistently by the Eddington factor,
%\begin{equation}
    %\label{eq:eddington_factor_in_terms_of_rho}
    %\eddington=\langle\mu^2,\rho\rangle_{\mu}.
%\end{equation}
%
% By the definition of $\rho$, this is consistent with our previous definition:
% %
% \begin{equation}
%     \eddington = \left<\mu^2,\rho\right>_{\mu} = \frac{\left<\mu^2,I \right>_\mu}{E_r}- \frac{3}{2}\frac{F}{E_r}\underbrace{\left< 1,\mu^3 \right>_{\mu}}_{=0} = \frac{\left< \mu^2, I \right>_{\mu}}{\left< 1, I \right>_{\mu}}.
% \end{equation}
%

Unlike the standard formulation, the conditional formulation confines the diffusion asymptotics and the energy exchange to the moment system. To see the diffusion limit, we take $\epsilon\to 0$. Assuming $\sigma\geq\sigma_{\min}>0$ and a formal expansion in $\epsilon$, the leading-order balance in Eq.~\eqref{eq:cond_rad_transport_eqn} gives $\sigma T^4\left(1/2-\rho\right)=0$, hence
\begin{equation}
\lim_{\epsilon\to 0} \rho =1/2.
\end{equation}
Integrating, $\eddington=\langle\mu^2,1/2\rangle_\mu$ in the limit, so
\begin{equation}
    \lim_{\epsilon\to 0}\eddington = \frac{1}{3}.
\end{equation}
Using Equation \eqref{eq:mat_ener_eqn} in Equation \eqref{eq:rad_ener_eqn}, we arrive at
\begin{equation}
 \epsilon^2\frac{\partial E_r}{\partial t} + \epsilon\frac{\partial F}{\partial z} = -\epsilon^2C_v\frac{\partial T}{\partial t},
\end{equation}
which is equivalent to
\begin{equation}
 \left[\frac{\partial E_r}{\partial t}+C_v\frac{\partial T}{\partial t}\right]+ \frac{1}{\epsilon}\frac{\partial F}{\partial z}=0. \label{eq:deriving_diffusion_cont_I}
\end{equation}
From Equation \eqref{eq:rad_flux_eqn}, we have
\begin{equation}
    F=-\frac{\epsilon}{\sigma}\frac{\partial}{\partial z}(\eddington E_r)-\frac{\epsilon^2}{\sigma}\frac{\partial F}{\partial t}.
\end{equation}
Substituting this into Equation \eqref{eq:deriving_diffusion_cont_I}, we arrive at
\begin{equation}
 \left[\frac{\partial E_r}{\partial t}+C_v\frac{\partial T}{\partial t}\right]+ \frac{1}{\epsilon}\frac{\partial}{\partial z}\left(-\frac{\epsilon}{\sigma}\frac{\partial}{\partial z}(\eddington E_r)-\frac{\epsilon^2}{\sigma}\frac{\partial F}{\partial t}\right)=0, \label{eq:deriving_diffusion_cont_II}
\end{equation}
which becomes
\begin{equation}
 \left[\frac{\partial E_r}{\partial t}+C_v\frac{\partial T}{\partial t}\right]- \frac{\partial}{\partial z}\left(\frac{1}{\sigma}\frac{\partial}{\partial z}(\eddington E_r)\right)-\epsilon\frac{\partial}{\partial z}\left(\frac{1}{\sigma}\frac{\partial F}{\partial t}\right)=0. \label{eq:deriving_diffusion_cont_III}
\end{equation}
Taking $\epsilon \to 0$, the last term vanishes and Equation \eqref{eq:mat_ener_eqn} gives $E_r=T^4$. Together with $\eddington\to 1/3$, we formally recover the nonlinear diffusion equation \eqref{eq:non_linear_diffusion}. Defining the total energy $U=E_r+C_vT$, it can be written compactly as
\begin{equation}
 \frac{\partial U}{\partial t}- \frac{\partial}{\partial z}\left(\frac{1}{3\sigma}\frac{\partial}{\partial z}\left( T^4\right)\right)=0. \label{eq:non_linear_diffusion_U}
\end{equation}

To see energy conservation, we add Equations \eqref{eq:rad_ener_eqn} and \eqref{eq:mat_ener_eqn} to obtain
\begin{equation}
    \frac{\partial U}{\partial t}+\frac{1}{\epsilon}\frac{\partial F}{\partial z} =0 .
\end{equation}
Integrating over the physical domain $z\in [0,L]$ gives
\begin{equation}
\frac{d}{dt}\int_{0}^L U\,dz=-\frac{1}{\epsilon}\int_{0}^L\frac{\partial F}{\partial z}\,dz = \frac{1}{\epsilon}\bigl(F(0)-F(L)\bigr).
\end{equation}
For periodic or reflecting ($F=0$) boundaries, the right-hand side vanishes and the total energy $U$ is conserved. For inflow boundaries such as the Marshak problem, the change in total energy equals the net boundary inflow.

%% file: Sections/sec_numerical_method.tex
\section{Numerical methods}
\label{sec:numerical_methods}
We propose a semi-Lagrangian method for the conditional radiation intensity, Eq.~\eqref{eq:cond_rad_transport_eqn}, coupled with a staggered finite-difference method for the moment--temperature system, Eqs.~\eqref{eq:rad_ener_eqn}--\eqref{eq:mat_ener_eqn}. The resulting scheme conserves total energy discretely and preserves the diffusion limit. We begin with the discretization in angle.
\subsection{Angle discretization}
\label{sec:angle_discretization}
To discretize in angle, we use the discrete ordinates method with the nodes and weights of the double-Gauss quadrature~\cite{sykes1951approximate}, which we denote by $D_{N_{\mu}}$.
This rule divides the interval $[-1,1]$ into the two halves $[-1,0]$ and $[0,1]$ and places an $N_{\mu}$-point Gauss--Legendre rule on each half; the $D_{N_{\mu}}$ rule is the union of both sets of nodes and weights, given a total of $2N_{\mu}$ nodes and weights respectively.

Each half-range rule is exact for polynomials of degree up to $2N_\mu-1$ on its half interval. This matters for the boundary conditions of the Marshak wave test (Section~\ref{sec:MW_BC}), which require accurate half-range moments of $\rho$,
\begin{equation}
\int_{-1}^0\rho\,d\mu,\quad \int_{-1}^0\mu\rho\,d\mu,\quad \int_{0}^1\rho\,d\mu,\quad\int_{0}^1\mu\rho\,d\mu.
\end{equation}
On the full interval the rule is likewise exact for polynomials of degree up to $2N_\mu-1$, so the moments $\langle\mu^k,p\rangle_\mu$, $k=0,1,2$, are exact for polynomials $p$ of degree at most $2N_\mu-1-k$. In particular, for $N_\mu\geq 2$ the moments $\langle1,1\rangle_\mu=2$, $\langle\mu,1\rangle_\mu=0$ and $\langle\mu^2,1\rangle_\mu=2/3$ are reproduced exactly.

Let $\{\mu_m,w_m\}_{m=1}^{2N_{\mu}}$ be the nodes and weights of the $D_{N_{\mu}}$ quadrature. The conditional equation then becomes a system for $\bm \rho=(\rho^1,\rho^2,\dots,\rho^{2N_{\mu}})$,
\begin{equation}
    \epsilon^2\frac{\partial \rho^m}{\partial t} + \epsilon\mu_m \frac{\partial \rho^m}{\partial z}=
    E_r^{-1}\left[\sigma T^4 \left(\frac{1}{2}-\rho^m\right) + \epsilon\rho^m \left(\frac{\partial F}{\partial z} -\mu_m
    \frac{\partial E_r}{\partial z}  \right)+\frac{3}{2}\epsilon\mu_m \left(\frac{\partial}{\partial z}
    \left(\eddington E_r \right)-\mu_m \frac{\partial F}{\partial z}\right)\right].
\end{equation}
From now on, $m$ superscripts denote angle indices. Moments are evaluated with the quadrature,
\begin{equation}
\langle\bm{\delta},\bm{\theta}\rangle_{D_{N_{\mu}}}=\sum_{m=1}^{2N_{\mu}}w_m\delta^m\theta^m,
\end{equation}
and, with slight abuse of notation, the discrete Eddington factor is
\begin{equation}
    \eddington(z,t) = \sum_{m=1}^{2N_{\mu}}w_{m}\mu_m^2\rho^m(z,t).
\end{equation}

\subsection{Moment--temperature system discretization}
\label{sec:mt_discretization}
\begin{figure}
    \centering
    \includegraphics[width=0.8\linewidth]{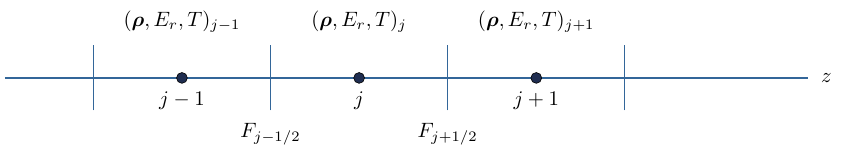}
    \caption{Staggered grid for solution variables. Scalar quantities $\bm \rho,\,E_r$ and $T$ live at the cell centers $j$, while the vector $F$ lives at faces $j+\frac{1}{2}$.}
    \label{fig:staggered_grid}
\end{figure}

We discretize $z\in \Omega_z=[0,L_z]$ on a staggered mesh: the scalar fields $\rho$, $E_r$ and $T$ are cell-centered, and the flux $F$ is face-centered. See Figure \ref{fig:staggered_grid}. We divide $\Omega_z$ uniformly into $N_z$ cells of width $\Delta z= L_z/N_z$,
\begin{equation}
    [z_{j-1/2},z_{j+1/2}],\qquad 1\leq j\leq  N_z,
\end{equation}
where $z_{1/2}=0$ and $z_{j+1/2}=j\Delta z$ are the cell faces and
\begin{equation}
z_j=\frac{z_{j+1/2}+z_{j-1/2}}{2}
\end{equation}
are the cell centers. The center grid and the face grid are
\begin{equation}
    \mathcal{G}_{\mathrm{c}}=\left\{z_j:1\leq j\leq N_z\right\},\qquad
    \mathcal{G}_{\mathrm{f}}=\{z_{j+1/2}: 0\leq j\leq N_z\}.
\end{equation}
In general, $f_{k}$ denotes the approximation of $f$ at $z_k$. With $\bm{\rho}_j=(\rho^1_j,\dots,\rho^{2N_{\mu}}_j)$ and $\bm{\mu}=(\mu_1,\dots,\mu_{2N_\mu})$, the discrete Eddington factor is
\begin{equation}
    \eddington_j=\langle\bm\mu^2,\bm\rho_j\rangle_{D_{N_{\mu}}}.
\end{equation}

Owing to the stiffness of the Moment-Temperature system we use backward Euler for time integration,
\begin{align}
    \frac{E_{r,j}^{(n+1)}-E_{r,j}^{(n)}}{\Delta t}+\frac{1}{\epsilon}\frac{F^{(n+1)}_{j+1/2}-F^{(n+1)}_{j-1/2}}{\Delta z}&=\frac{\sigma_j}{\epsilon^2}\left[(T_j^{(n+1)})^4-E_{r,j}^{(n+1)}\right],\label{eq:discretized_energy}\\
    \frac{F^{(n+1)}_{j+1/2}-F^{(n)}_{j+1/2}}{\Delta t}+\frac{1}{\epsilon}\frac{\eddington^{(n+1)}_{j+1}E^{(n+1)}_{r,j+1}-\eddington^{(n+1)}_{j}E^{(n+1)}_{r,j}}{\Delta z}&=-\frac{\tilde{\sigma}_{j+1/2}}{\epsilon^2}F_{j+1/2}^{(n+1)},\label{eq:discretized_flux}\\
    C_v\frac{T_j^{(n+1)}-T_j^{(n)}}{\Delta t} &= \frac{\sigma_j}{\epsilon^2}\left(E_{r,j}^{(n+1)}-(T_j^{(n+1)})^4\right).
    \label{eq:discretized_mat_temp}
\end{align}
Here $\sigma_j=\sigma(T^{(n+1)}_j)$, and $\tilde{\sigma}_{j+1/2}$ is the harmonic average across the interface,
\begin{equation}
    \tilde{\sigma}_{j+1/2}=\frac{2}{\frac{1}{\sigma_j}+\frac{1}{\sigma_{j+1}}}.
\end{equation}

\subsection{Semi-Lagrangian method for the conditional radiation intensity $\rho$}
\label{sec:SL}
We discretize Equation~\eqref{eq:cond_rad_transport_eqn} for the conditional radiation intensity $\rho$ with a semi-Lagrangian method. First we describe how the spatial derivatives in the source term are discretized. At $z_j$, we approximate $\partial F/\partial z$ by the divided difference
\begin{equation}
    \left.\frac{\partial F}{\partial z}\right|_{z=z_j}\approx \frac{F_{j+1/2}-F_{j-1/2}}{\Delta z}.
\end{equation}

For $W=E_r$ or $W=\eddington E_r$, the divided difference $\Delta_{j+1/2}W=(W_{j+1}-W_{j})/\Delta z$ lives on the face $z_{j+1/2}$. We interpolate it linearly to $z_j$, denoting the linear interpolation operator by $\mathcal{I}_{h}$:

\begin{equation}
    \left.\frac{\partial W}{\partial z}\right|_{z=z_j}\approx \mathcal{I}_{h}\left[\Delta_{j+1/2}W\right](z_j)=\frac{W_{j+1}-W_{j-1}}{2\Delta z}.
\end{equation}

Now for Dirichlet boundary conditions given the values $W_L$ (left end point boundary condition) and $W_R$ (right end point boundary condition), in those points we approximate the derivative in the following way, 

\begin{equation}
    \Delta_{1/2}W= \frac{2(W_{1}-W_{L})}{\Delta z},
\end{equation}
and
\begin{equation}
    \Delta_{N_{z}+1/2}W= \frac{2(W_R-W_{N_z})}{\Delta z},
\end{equation}

then

\begin{equation}
    \left.\frac{\partial W}{\partial z}\right|_{z=z_1}\approx \mathcal{I}_{h}\left[\Delta_{1/2}W\right](z_1)=\frac{W_{2}+W_{1}-2W_{L}}{2\Delta z}.
\end{equation}

and
\begin{equation}
    \left.\frac{\partial W}{\partial z}\right|_{z=z_{N_z}}\approx \mathcal{I}_{h}\left[\Delta_{N_z+1/2}W\right](z_{N_z})=\frac{2W_R-W_{N_z}-W_{N_z-1}}{2\Delta z}.
\end{equation}

and just in general for every interior cell point

\begin{equation}
    \mathcal{I}_{h}[\Delta_{j+1/2}W](z_j)=\frac{1}{2}[\Delta_{j-1/2}W+\Delta_{j+1/2}W].
\end{equation}

The streaming part is advanced exactly along characteristics, with departure point $z_j-\mu_m\Delta t/\epsilon$, and the sources are treated with backward Euler. For each $m$ and $j$,
\begin{align}
    (\rho_j^m)^{(n+1)}&=\mathcal{I}_h[(\rho^m)^{(n)}](z_j-\mu_m\Delta t/\epsilon)\nonumber\\
    &+\Delta t    (E_{r,j}^{(n+1)})^{-1}\left[\frac{\sigma_j}{\epsilon^2} (T_j^{(n+1)})^4 \left(\frac{1}{2}-(\rho_j^m)^{(n+1)}\right)\right.\nonumber\\
    &+ \frac{1}{\epsilon}(\rho_j^m)^{(n+1)} \left(\frac{F^{(n+1)}_{j+1/2}-F^{(n+1)}_{j-1/2}}{\Delta z} -\mu_m
    \mathcal{I}_h\left[\Delta_{j+1/2}E_r^{(n+1)}\right](z_j)\right) \nonumber\\
    &+\left.\frac{3}{2\epsilon}\mu_m \left(
     \mathcal{I}_h\left[\Delta_{j+1/2}(\eddington E_r)^{(n+1)}\right](z_j)-\mu_m \frac{F^{(n+1)}_{j+1/2}-F^{(n+1)}_{j-1/2}}{\Delta z}\right)\right].
\end{align}
For the Marshak problem, departure points outside the domain take the boundary data of Section~\ref{sec:MW_BC}.

Defining
\begin{equation}
    \Sigma_j^{m,(n+1)}=
     \mathcal{I}_h\left[\Delta_{j+1/2}(\eddington E_r)^{(n+1)}\right](z_j)-\mu_m \frac{F^{(n+1)}_{j+1/2}-F^{(n+1)}_{j-1/2}}{\Delta z}
\end{equation}
and
\begin{equation}
    \Gamma^{m,(n+1)}_j= \mu_m
    \mathcal{I}_h\left[\Delta_{j+1/2}E_r^{(n+1)}\right](z_j)-\frac{F^{(n+1)}_{j+1/2}-F^{(n+1)}_{j-1/2}}{\Delta z},
\end{equation}
and solving for $(\rho_j^m)^{(n+1)}$ gives
\begin{equation}
    (\rho_j^m)^{(n+1)}= \frac{2\epsilon^2E_{r,j}^{(n+1)}\mathcal{I}_h[(\rho^{m})^{(n)}](z_j-\mu_m\Delta t/\epsilon) + \Delta t\sigma_j^{(n+1)}(T_j^{(n+1)})^4+3\epsilon\mu_m\Delta t\Sigma_j^{m,(n+1)}}{2\epsilon^2E_{r,j}^{(n+1)} + 2\Delta t \sigma_j^{(n+1)}(T_j^{(n+1)})^4 + 2\epsilon\Delta t\Gamma_j^{m,(n+1)}}.
    \label{eq:rho_update}
\end{equation}

\begin{remark}
    The update \eqref{eq:rho_update} is well defined provided
    $2\epsilon^2E_{r,j}+2\Delta t\,\sigma_jT_j^4+2\epsilon\Delta t\,\Gamma_j^m>0$.
    This holds unconditionally when $\Gamma_j^m\geq 0$; for $\Gamma_j^m<0$ it requires
    \begin{equation}
        \frac{\Delta t\,|\Gamma_j^m|}{E_{r,j}} \;<\; \epsilon+\frac{\Delta t\,\sigma_jT_j^4}{\epsilon\,E_{r,j}} .
    \label{eq:stab_condition}
    \end{equation}
    At a radiation front, $\Gamma_j^m$ contains $\mu_m\,\partial_zE_r<0$ for the directions $\mu_m>0$
    moving into the cold material, and the central slope of $E_r$, computed across the front, is
    divided by the very small value $E_{r,j}$ of the cold cell. The quotient
    $\Gamma_j^m/E_{r,j}$ then becomes large and negative and the condition fails, which motivates the
    limiter of Section~\ref{sec:limiter}.
\end{remark}

\subsection{Limiter for $\frac{\partial E_r}{\partial z}$}
\label{sec:limiter}
By the remark following Eq.~\eqref{eq:rho_update}, the update for $\rho$ is well defined only if,
whenever $\Gamma_j^m<0$, \eqref{eq:stab_condition} is satisfied. The slope of $E_r$ enters $\Gamma_j^m$ through the term $\mu_m\mathcal{I}_h[\Delta_{j+1/2}E_r](z_j)$, so the left-hand side of Eq.~\eqref{eq:stab_condition} contains the quotient $\mu_m\,\mathcal{I}_h[\Delta_{j+1/2}E_r](z_j)/E_{r,j}$: what matters is the slope of $E_r$
\emph{relative to} $E_{r,j}$, not the slope itself. At a radiation front $\partial_zE_r<0$, so this
term is negative for every direction $\mu_m>0$ moving into the cold material, and it is the term
that can violate Eq.~\eqref{eq:stab_condition}.

At a front propagating into cold material, $E_r$ can decrease by many orders of magnitude from one cell
to the next. At the first cold cell $z_j$ the central slope is dominated by the hot neighbour,
$E_{r,j-1}\gg E_{r,j}$, and the quotient $|\mathcal{I}_h[\Delta_{j+1/2}E_r](z_j)|\,\Delta z/E_{r,j}$ is of
the order of $E_{r,j-1}/E_{r,j}$, which exceeds $10^{14}$ in our computations even though the slope
itself is of moderate size. Condition~\eqref{eq:stab_condition} then fails. We observe that before the code crashes the moment--temperature iteration may produce negative $E_r$ and $T$ ( See Section~\ref{sec:mw_test}). To prevent this we limit the slope of $E_r$ used in $\Gamma_j^m$.

The unlimited slope is the central one,
$s_j=\mathcal{I}_h[\Delta_{j+1/2}E_r](z_j)=\tfrac12\left(\Delta_{j-1/2}E_r+\Delta_{j+1/2}E_r\right)$,
with $\Delta_{j+1/2}E_r=(E_{r,j+1}-E_{r,j})/\Delta z$; in the two boundary cells the boundary value is
used at a distance $\Delta z/2$. The limited slope is
\begin{equation}
    \tilde s_j=\mathrm{minmod}\left(s_j,\,\theta\Delta_{j-1/2}E_r,\,\theta\Delta_{j+1/2}E_r\right),
    \qquad \theta\in \{1,2\},
\end{equation}
where $\mathrm{minmod}(a,b,c)=\mathrm{sign}(a)\min(|a|,|b|,|c|)$ if $a$, $b$ and $c$ have the same
sign, and $0$ otherwise. This is the generalized minmod limiter~\cite{van1997towards}. It returns the
central slope unless the central slope exceeds $\theta$ times one of the one-sided differences, in which
case it returns $\theta$ times the smaller one-sided difference; at local extrema it returns zero. For
$\theta=2$ it is the monotonized central limiter, and for $\theta=1$ it reduces to the classical minmod
limiter $\tilde s_j=\mathrm{minmod}\left(\Delta_{j-1/2}E_r,\Delta_{j+1/2}E_r\right)$, the most restrictive
member of the family. Unless stated otherwise we use $\theta=2$.

The property that matters for Eq.~\eqref{eq:stab_condition} is that the limited slope is bounded
relative to $E_{r,j}$. If $\tilde s_j\neq0$, both one-sided differences have the same sign and
$|\tilde s_j|\le\theta\min\left(|\Delta_{j-1/2}E_r|,|\Delta_{j+1/2}E_r|\right)$. On the side where $E_r$
decreases, positivity of $E_r$ gives $|\Delta_{j\pm1/2}E_r|\,\Delta z<E_{r,j}$. Hence, for any positive
$E_r$,
\begin{equation}
    \frac{|\tilde s_j|\,\Delta z}{E_{r,j}}\le \theta
    \label{eq:limiter_bound}
\end{equation}
($2\theta$ in the two boundary cells, because of the half-cell distance). With the limited slope, the
contribution of the slope of $E_r$ to the left-hand side of Eq.~\eqref{eq:stab_condition} is therefore
bounded,
\begin{equation}
    \frac{\Delta t\,|\mu_m\,\tilde s_j|}{E_{r,j}} \;\le\; \frac{\theta\,|\mu_m|\,\Delta t}{\Delta z},
\end{equation}
independently of how small $E_{r,j}$ is. In the cold cells immediately ahead of the front, where $E_r$ is smallest and the downstream neighbour is equally cold, $\tilde s_j=0$ and this contribution vanishes. 
\begin{remark}
    We clarify that the limiter only modifies the quantity $\partial_zE_r$ inside $\Gamma$. $E_r$ is not modified throughout the simulation.
\end{remark}
\begin{remark}
    Our experiments show that the other partial derivative terms $\partial F/\partial z$ and $\partial(\eddington E_r)/\partial z$ in the  conditional formulation remain stable through the simulation. There is no need to applying the limiter procedure on them.
\end{remark}

\subsection{Invariance preservation of \texorpdfstring{$\bm{\rho}$}{rho}}
\label{sec:invariance_rho}
%\subsection{Invariance preservation of $\bm \rho$}
%\label{sec:invariance_rho}
The two constraints \eqref{eq:invariant_preservation_constrain} must be preserved; otherwise we obtain instabilities or unphysical solutions. We now describe the invariance routine. The invariants to enforce at the discrete level are
\begin{equation}
    \langle \bm 1, \bm{\rho}_j \rangle_{D_{N_{\mu}}}=\sum_{m=1}^{2N_{\mu}}w_m\rho^m_j=1
    \label{eq:discretized_zero_invariant}
\end{equation}
and
\begin{equation}
    \langle \bm\mu, \bm{\rho}_j\rangle_{D_{N_{\mu}}}=\sum_{m=1}^{2N_{\mu}}w_m\mu_m\rho^m_j=0,
    \label{eq:discretized_first_invariant}
\end{equation}
or, in vector form,
\begin{equation*}
    \bm{w}\cdot\bm{\rho}_j=1\quad\text{ and }\quad(\bm{w}\odot\bm{\mu})\cdot \bm{\rho}_j=0.
\end{equation*}
These are not satisfied automatically: as the solution evolves, the time integration incurs an invariant error $\bm{e}$. If
\begin{equation}
    \bm{\rho}_j^{(n+1)}=\bm{\rho}_j^{(n)}+\Delta {\bm L}_j,
\end{equation}
then
\begin{equation}
    \bm{e}_j= \sum_{m=1}^{2N_{\mu}}w_m\begin{pmatrix}
        1\\
        \mu_m
    \end{pmatrix} \left((\rho^m_j)^{(n+1)}-(\rho_j^m)^{(n)}\right)=\sum_{m=1}^{2N_{\mu}}w_m\begin{pmatrix}
        1\\
        \mu_m
    \end{pmatrix} \Delta L^m_j,
\end{equation}
where
\begin{equation}
    \Delta \mathbf{L}_j = (\Delta L^1_j, \Delta L^2_j,\dots, \Delta L^{2N_{\mu}}_j).
\end{equation}
Let $\mathbf{C}\in\mathbb{R}^{2\times 2N_{\mu}}$ be the matrix with columns
    \begin{equation}
        \mathbf{C}_{:,m}=\begin{pmatrix}
        w_m\\
        w_m\mu_m
        \end{pmatrix}.
    \end{equation}
Then
\begin{equation}
		\bm{e}_j=\mathbf{C}\,\Delta \mathbf{L}_j.
\end{equation}
To preserve the invariants during time marching, we modify $\Delta \mathbf{L}_j$ so that $\bm{e}_j=\bm{0}$. We achieve this with an $L^2$ projection $\Pi$ onto the kernel of $\mathbf{C}$. For each $j$, given $\bm{\rho}_j^{(n)}$:
\begin{itemize}
    \item compute the provisional update $\bm{\rho}_j^{*,(n+1)}$ from Eq.~\eqref{eq:rho_update};
    \item compute $\Delta \mathbf{L}_j= \bm{\rho}_j^{*,(n+1)}-\bm{\rho}_j^{(n)}$;
    \item compute the $L^2$ projection $\Pi(\Delta\mathbf{L}_j)$ of $\Delta \mathbf{L}_j$ onto the kernel of $\mathbf{C}$;
    \item obtain the corrected update
    \begin{equation}
        \bm{\rho}_j^{(n+1)}=\bm{\rho}_j^{(n)}+\Pi(\Delta \mathbf{L}_j).
    \end{equation}
\end{itemize}
The invariants are then preserved exactly:
\begin{equation}
    \bm{e}_j=\mathbf{C}\bm{\rho}_j^{(n+1)}-\mathbf{C}\bm{\rho}_j^{(n)}=\mathbf{C}\,\Pi(\Delta \mathbf{L}_j)=\mathbf{0}.
\end{equation}

\subsubsection{Computing $\Pi$}
Since $\rho$ need not be positive, no positivity constraint is imposed, and the correction reduces to an $L^2$ projection. Given $\Delta\mathbf{L}$, $\Delta\mathbf{L}_{\mathrm{min}}=\Pi(\Delta\mathbf{L})$ is the minimizer of
    \begin{align*}
        &\min\frac{1}{2}(\Delta \mathbf{L}_{\min}-\Delta\mathbf{L})^T\mathbf{W}(\Delta \mathbf{L}_{\min}-\Delta\mathbf{L})\\
        &\text{s.t. } \mathbf{C}\,\Delta \mathbf{L}_{\min}=\mathbf{0},
    \end{align*}
where $\mathbf{W}\in\mathbb{R}^{2N_{\mu}\times 2N_{\mu}}$ is the diagonal matrix of the $D_{N_\mu}$ weights, $W_{mm}=w_m$, and $\mathbf{I}$ is the $2N_{\mu}\times 2N_{\mu}$ identity matrix. By the method of Lagrange multipliers,
    \begin{equation}
        \Delta {\bf L}_{\min}=[\mathbf{I}-\mathbf{W}^{-1}\mathbf{C}^T(\mathbf{C}\mathbf{W}^{-1}\mathbf{C}^T)^{-1}\mathbf{C}]\Delta\mathbf{L}.
    \end{equation}
For the symmetric double-Gauss quadrature $D_{N_\mu}$ rule ($N_\mu\geq2$), $\sum_{m=1}^{2N_{\mu}} w_m=2$, $\sum_{m=1}^{2N_{\mu}} w_m\mu_m=0$ and $\sum_{m=1}^{2N_{\mu}} w_m\mu_m^2=2/3$, so the projection reduces to
\begin{equation}
    [\Pi(\Delta\mathbf{L})]^k=\Delta L^k-\frac12\sum_{m=1}^{2N_{\mu}} w_m\Delta L^m-\frac32\mu_k\sum_{m=1}^{2N_{\mu}} w_m\mu_m\Delta L^m;\label{eq:nice_proj_formula}
\end{equation}
that is, it removes the discrete $P_0$ and $P_1$ components of the increment. As $\epsilon\to0$, the provisional update tends to $1/2$, which already satisfies the constraints, so the projection does not affect the asymptotic limit. See Section \ref{sec:AP_property}.
\subsection{The full numerical method}
\label{sec:full_method}
Each time step $t^{(n)}\to t^{(n+1)}$ is a fixed-point (outer) iteration over $s=0,1,\dots$, started from $\bm U^{(0)}=\bm U^{(n)}$ with $\bm U=(\bm\rho,E_r,F,T)$:
\begin{enumerate}
    \item compute the Eddington factor $\eddington^{(s)}_j=\langle \bm\mu^2,\bm\rho^{(s)}_j\rangle_{D_{N_{\mu}}}$;
    \item solve the moment--temperature system, Eqs.~\eqref{eq:discretized_energy}--\eqref{eq:discretized_mat_temp}, with $\eddington^{(s)}$ for $(E_r,F,T)^{(s+1)}$, with $\sigma^{(s)}=\sigma(T^{(s)})$. (Section~\ref{sec:nl_solve_mt});
    \item compute the provisional $\bm\rho^{*}_j$ from Eq.~\eqref{eq:rho_update}, using $(E_r,F,T)^{(s+1)}$, $\eddington^{(s)}$, $\sigma^{(s)}$ and the limited gradient of $E_r^{(s)}$. (Section~\ref{sec:limiter});
    \item apply the projection of Section~\ref{sec:invariance_rho} relative to $\bm\rho^{(n)}$ to obtain $\bm\rho^{(s+1)}_j$, which satisfies $\langle(\bm1,\bm\mu)^\top,\bm\rho_j\rangle_{D_{N_\mu}}=(1,0)^\top$.
\end{enumerate}
Because $\eddington$ couples $\bm\rho$ to the moments and the moments enter Eq.~\eqref{eq:rho_update}, steps 1--4 are repeated until convergence, and then $\bm U^{(n+1)}=\bm U^{(s+1)}$ (Algorithm~\ref{alg:conditional-trt}).

\subsection{Nonlinear solve for the moment--temperature system} \label{sec:nl_solve_mt}

We require an efficient and robust solver for the nonlinear moment--temperature system \eqref{eq:discretized_energy}--\eqref{eq:discretized_mat_temp}. Given $\eddington$, at each outer iteration a nonlinear system of the form
\begin{equation}
    \begin{bmatrix}
        \mathbf{M}_E&\mathbf{D}_E&-\mathbf{B}(\cdot)\\
        \mathbf{D}_{F}(\eddington)&\mathbf{M}_F& \\
        -\mathbf{M}_T&&\tilde{\mathbf{B}}(\cdot)
    \end{bmatrix} \begin{bmatrix}
        \mathbf{E}\\
        \mathbf{F}\\
        \mathbf{T}
    \end{bmatrix}=\begin{bmatrix}
        \mathbf{s}_E\\
        \mathbf{s}_F\\
        \mathbf{s}_T\\
    \end{bmatrix}
    \label{eq:matrix_mt_system}
\end{equation}

% \begin{align*}
%     \bar{\sigma}E^{(n+1)}_{j,r}+\frac{1}{\epsilon}\frac{F^{(n+1)}_{j+1/2}-F^{(n+1)}_{j-1/2}}{\Delta z} -\frac{\sigma}{\epsilon^2}B(T_j^{(n+1)})&= \frac{1}{\Delta t}E_{j,r}^{(n)}\\
%     %%%
%     \frac{1}{\epsilon}\frac{\eddington^{(n+1)}_{j+1} E_{j+1,r}^{(n+1)}-\eddington^{(n+1)}_j E_{j,r}^{(n+1)}}{\Delta z}+\hat{\sigma} F_{j+1/2}^{(n+1)}
%      &=\frac{1}{\Delta t}F_{j+1/2}^{(n)}   \\
%     %%%
%     -\frac{\sigma}{\epsilon^2 }\left(E_{j,r}^{(n+1)}\right)+\tilde{B}(T_j^{(n+1)})&= C_v \frac{T_j^{(n)}}{\Delta t} .
% \end{align*}

must be solved where $\mathbf{M}_E,\,\mathbf{M}_F,$ and $\mathbf{M}_T$, are mass matrices with coefficients $\sigma_{E}$, $\sigma_{F}$ and $\sigma_T$, with
\begin{equation}
    \sigma_{E,j}=\frac{1}{\Delta t}+\frac{\sigma_j}{\epsilon^2}
\end{equation}    
\begin{equation}
    \sigma_{F,j+1/2}=\frac{1}{\Delta t}+\frac{\tilde{\sigma}_{j+1/2}}{\epsilon^2}
\end{equation}    
\begin{equation}
    \sigma_{T,j}=\frac{\sigma_j}{\epsilon^2},
\end{equation}
\begin{equation}
    \mathbf{B}(\mathbf{T})_j=\frac{\sigma_j}{\epsilon^2}T_j^4,\qquad \tilde{\mathbf{B}}(\mathbf{T})_j=\frac{C_v}{\Delta t}T_j+\frac{\sigma_j}{\epsilon^2}T_j^4.
\end{equation}

where $B(T)=T^4$ and $(\cdot)$ indicates that an operator is nonlinearly dependent on the argument in the solution in the vector associated with its location in the $3\times 3$ matrix.  $\mathbf{D}_{\bE}$ is the finite difference matrix applied on the fluxes and $\mathbf{D}_{\bF}(\eddington)$ is the discretization of the operator $\partial(\eddington \cdot )/\partial z$. The source terms $\mathbf{s}_{\bE}$, $\mathbf{s}_{\bF}$ and $\mathbf{s}_{\bT}$ include in some cases the discretized boundary conditions. This system is solved with a Newton-type iteration where the temperature is nonlinearly eliminated locally at each point in space. At a high level, the algorithm proceeds as follows. The Jacobian of the nonlinear system is assembled. The energy balance and flux equations are linearly eliminated, forming a Schur complement for the energy density only. The global Schur complement is inverted producing a new energy density. Given the new energy density, the temperature is nonlinearly solved. These steps are repeated until the temperature and energy density converge.

We now fill in the details of the high-level algorithm. For a general non-linear equation $f(u)=b$, Newton's iteration takes the form:
\begin{equation}
    f(u_0)+\left.\frac{\partial f}{\partial u}\right|_{u=u_0}(u-u_0)=b \rightarrow u=u_0+\left(\left.\frac{\partial f}{\partial u}\right|_{u=u_0}\right)^{-1}(b-f(u_0)),
\end{equation}
where the $(\cdot)_0$ denotes the previous solution iterate or the inital guess. Newton's method applied to Equation \eqref{eq:matrix_mt_system} yields:

\begin{equation*}
    \begin{bmatrix}
        \mathbf{M}_E&\mathbf{D}_E&-\mathbf{B}(\cdot)\\
        \mathbf{D}_{F}(\eddington)&\mathbf{M}_F& \\
        -\mathbf{M}_T&&\tilde{\mathbf{B}}(\cdot)
    \end{bmatrix} \begin{bmatrix}
        \mathbf{E}_0\\
        \mathbf{F}_0\\
        \mathbf{T}_0
    \end{bmatrix}+    \begin{bmatrix}
        \mathbf{M}_E&\mathbf{D}_E&-\delta\mathbf{B}(\cdot)\\
        \mathbf{D}_{F}(\eddington)&\mathbf{M}_F& \\
        -\mathbf{M}_T&&\delta\tilde{\mathbf{B}}(\cdot)
    \end{bmatrix} \begin{bmatrix}
        \mathbf{E}-\mathbf{E}_0\\
        \mathbf{F}-\mathbf{F}_0\\
        \mathbf{T}-\mathbf{T}_0
    \end{bmatrix}=\begin{bmatrix}
        \mathbf{s}_E\\
        \mathbf{s}_F\\
        \mathbf{s}_T\\
    \end{bmatrix},
\end{equation*}
where $\delta\mathbf{B}$ and $\delta\tilde{\mathbf{B}}$ are the linearized emission operators
\begin{equation}
\delta\mathbf{B}_{jj}=\frac{\sigma_j}{\epsilon^2}\left.\frac{\partial B}{\partial T}\right|_{T=T_0}=\frac{4\sigma_j}{\epsilon^2}(T_{j})_0^3.
\end{equation}
and
\begin{equation}
\delta\tilde{\mathbf{B}}_{jj}=\frac{C_v}{\Delta t}+\frac{4\sigma_j}{\epsilon^2}(T_{j})_0^3.
\end{equation}
Notice that we are updating the opacities $\sigma$ at each iteration with the values of $\bT$ in the previous iteration i.e $\bT_0$, in other words we are ``lagging'' the cross-sections inside the iterations i.e., $\sigma_{\star}:=\sigma_{\star}(\bT_0)$. This also means that, within the linearization, only $B(T)$ depends on temperature; the inner iteration is therefore a Picard linearization in $\sigma$ combined with Newton in $B(T)$. Then the Newton approximation, simplifies to:
\begin{equation*}
    \begin{bmatrix}
        \mathbf{M}_E&\mathbf{D}_E&-\delta\mathbf{B}\\
        \mathbf{D}_{F}(\eddington)&\mathbf{M}_F& \\
        -\mathbf{M}_T&&\delta\tilde{\mathbf{B}}
    \end{bmatrix} \begin{bmatrix}
        \mathbf{E}\\
        \mathbf{F}\\
        \mathbf{T}-\mathbf{T}_0
    \end{bmatrix}=
    \begin{bmatrix}
        \mathbf{s}_E+\mathbf{B}(\mathbf{T}_0)\\
        \mathbf{s}_F\\
        \mathbf{s}_T-\tilde{\mathbf{B}}(\mathbf{T}_0)\\
    \end{bmatrix}
\end{equation*}

Note that $\mathbf{M}_{\bF}$ and $\delta\tilde{\bf B}$  are diagonal matrices with non-zero diagonal elements, which can be inverted directly. Using these properties, the Jacobian can be factorized as follows:

\begin{equation}
    \begin{bmatrix}
        \mathbf{I}&\mathbf{D}_E\mathbf{M}_F^{-1}&-\delta\mathbf{B}(\delta\tilde{\mathbf{B}})^{-1}\\
             & \mathbf{I}&\\
             &           &\mathbf{I}
    \end{bmatrix}\begin{bmatrix}
        \mathbf{S} & &\\
        \mathbf{D}_F(\eddington)&\mathbf{M}_F&\\
        -\mathbf{M}_T&&\delta\tilde{\mathbf{B}}
    \end{bmatrix}
    \begin{bmatrix}
        \mathbf{E}\\
        \mathbf{F}\\
        \mathbf{T}-\mathbf{T}_0
    \end{bmatrix}=    \begin{bmatrix}
        \mathbf{s}_E+\mathbf{B}(T_0)\\
        \mathbf{s}_F\\
        \mathbf{s}_T-\tilde{\mathbf{B}}(T_0)\\
    \end{bmatrix}
\end{equation}
where 

\begin{equation}
    \mathbf{S}=\mathbf{M}_E-\mathbf{D}_E\mathbf{M}_F^{-1}\mathbf{D}_F(\eddington)-\delta\mathbf{B}(\delta\tilde{\mathbf{B}})^{-1}\mathbf{M}_T.
\end{equation}

is the \emph{Schur complement}. Applying the inverse of the first factor gives the Schur-complement equation 
\begin{equation}
        \mathbf{S}\mathbf{E}=
        (\mathbf{s}_E+\mathbf{B}(\bT_0))-\mathbf{D}_E\mathbf{M}_F^{-1}\mathbf{s}_F +\delta\mathbf{B}(\delta\tilde{\mathbf{B}})^{-1}(\mathbf{s}_T-\tilde{\mathbf{B}}(\bT_0))
\end{equation}

For periodic boundaries, $\mathbf{D}_F(\eddington)=\mathbf{G}\,\mathrm{diag}(\eddington)$ with $\mathbf{G}=-\mathbf{D}_E^{T}$, so $\mathbf{S}$ is not symmetric. However,
\begin{equation}
    \mathbf{S}\,\mathrm{diag}(\eddington)^{-1}=\bigl(\mathbf{M}_E-\delta\mathbf{B}(\delta\tilde{\mathbf{B}})^{-1}\mathbf{M}_T\bigr)\mathrm{diag}(\eddington)^{-1}+\mathbf{G}^T\mathbf{M}_F^{-1}\mathbf{G},
\end{equation}
where the first term is diagonal with entries of at least $1/(\Delta t\,\eddington_j)$. Hence $\mathbf{S}\,\mathrm{diag}(\eddington)^{-1}$ is symmetric positive definite whenever $\eddington_j>0$, and the Schur system can be solved for $\bm\Phi=\mathrm{diag}(\eddington)\mathbf{E}$ with preconditioned conjugate gradients; alternatively, GMRES can be applied to $\mathbf{S}$ directly.

The second factor then gives $\mathbf{F}$ from $\mathbf{E}$:
\begin{equation}
\mathbf{F}= \mathbf{M}_F^{-1}\left[\mathbf{s}_F-\mathbf{D}_F(\eddington)\mathbf{E}\right],
\end{equation}

A standard Newton method would continue the forward substitution to the temperature, resulting in a linear update of the form 
\begin{equation}
    \bT=\bT_0+\delta\tilde{\mathbf{B}}^{-1}(\mathbf{s}_T-\tilde{\mathbf{B}}(\bT_0)+\mathbf{M}_T\mathbf{E})\label{eq:Temp_linear_update}
\end{equation}
However such an update is prone to overshooting the temperature and can lead to non-physical negativities at intermediate stages of the Newton iteration that would crash the simulation. Instead, we apply \emph{non-linear elimination} where the energy balance equation is solved nonlinearly given an energy density $\mathbf{E}$. That is, 
\begin{equation}
    \tilde{\mathbf{B}}(\mathbf{T})=\mathbf{M}_T\mathbf{E}+\mathbf{s}_T.
    \label{eq:non_linear_elimination}
\end{equation}
is solved using a Newton iteration. Notice that this corresponds to the original nonlinear equation (i.e., the third row of Equation \eqref{eq:matrix_mt_system}) and not the linearized Jacobian. However, in effect, the Newton iteration is equivalent to repeatedly solving Equation \eqref{eq:Temp_linear_update} swapping $\bT$ with $\bT_0$ until the temperature converges and satisfies Equation \eqref{eq:non_linear_elimination} to iterative tolerances. Since the energy balance equation is not coupled in space, the temperature is eliminated pointwise. For each $j$, Eq.~\eqref{eq:non_linear_elimination} reads $\tilde{B}(T_j)=c_j$ with $c_j>0$; since $\tilde{B}$ is increasing and convex for $T>0$, it has a unique positive root, and Newton's method converges to it while remaining positive from any positive initial guess. It has been observed that nonlinear elimination reduces the likelihood of linearization induced negativities by advancing the temperature in lockstep with the energy density \cite{olivier2026efficientnonlinearsecondmoment}. To see the full details for the matrices that we are constructing here see Appendix \ref{sec:appendix_matrices_nls_mt}. The full algorithm including time integration, the outer iteration between the conditional radiation intensity and the moment-temperature system and the inner Newton-type iteration are outlined in Algorithm \ref{alg:conditional-trt}.

\begin{algorithm}
\caption{One time step of the conditional TRT scheme.}
\label{alg:conditional-trt}
\begin{algorithmic}[1]
\While{$t^{(n)}<t_{\max}$}
  \State $\bm U^{(0)}\gets\bm U^{(n)}$, $s\gets0$
  \Repeat \Comment{outer (fixed-point) iteration}
    \State $\eddington^{(s)}_j\gets\langle\bm\mu^2,\bm\rho^{(s)}_j\rangle_{S_{2N_\mu}}$
    \State (Marshak) compute $E_{L,R}^{(s)}$, $F_{L,R}^{(s)}$, $\rho_{L,R}^{(s)}$, $\eddington^{(s)}_{L,R}$ (Section~\ref{sec:MW_BC})
    \Repeat \Comment{inner Newton iteration, $\sigma:=\sigma(T^{(s)})$}
      \State assemble $\mathbf{S}$ and solve the Schur-complement system for $\mathbf{E}$
      \State $\mathbf{F}\gets\mathbf{M}_F^{-1}\bigl(\mathbf{s}_F-\mathbf{D}_F(\eddington^{(s)})\mathbf{E}\bigr)$
      \State solve $\tilde{\mathbf{B}}(\mathbf{T})=\mathbf{M}_T\mathbf{E}+\mathbf{s}_T$ pointwise for $\mathbf{T}$
    \Until{inner iteration converged}
    \State $\bm\rho^{*}\gets$ Eq.~\eqref{eq:rho_update} with $(E_r,F,T)^{(s+1)}$, $\eddington^{(s)}$ and the limited $\partial_zE_r$ (Section \ref{sec:limiter})
    \State $\bm\rho^{(s+1)}\gets\bm\rho^{(n)}+\Pi(\bm\rho^{*}-\bm\rho^{(n)})$
    \State $s\gets s+1$
  \Until{outer iteration converged}
  \State $\bm U^{(n+1)}\gets\bm U^{(s)}$, $t^{(n+1)}\gets t^{(n)}+\Delta t$
\EndWhile
\end{algorithmic}
\end{algorithm}

\subsubsection{Marshak boundary conditions} \label{sec:MW_BC}

Another important set of boundary conditions for the original problem \eqref{eq:1d_grey_rad_transport} is the so called Marshak boundary conditions.   Namely if we are solving the equations in the interval $[z_L,z_R]$, and given an incoming temperature from the left $T_L$ and an initial temperature $T_0$, we have the following set of inflow-outflow boundary conditions,
\begin{equation}
    I(z_L,\mu) =
    \left\{
        \begin{array}{ccc}
            \dfrac{T_L^4}{2} &\text{if}  & \mu > 0\\
            \\
         I(z^+_L,\mu) & \text{if} & \mu < 0 
        \end{array}\right.
        \label{eq:inflow_mw_gray}
\end{equation}
and 
\begin{equation}
    I(z_R,\mu) =
    \left\{
        \begin{array}{ccc}
            I(z^-_R,\mu) &\text{if}  & \mu > 0\\
            \\
         \dfrac{T_0^4}{2} & \text{if} & \mu < 0 
        \end{array}\right.
        \label{eq:outflow_mw_gray}
\end{equation}

Now, in the context of the conditional system we need to ensure we choose appropriate and consistent boundary conditions with \eqref{eq:inflow_mw_gray}-\eqref{eq:outflow_mw_gray}. There are different choices that you can make, in the following we will present ours at the continuous and discrete level.

At the continuous level to define the boundary conditions at $z_L$, we define the following quantities, 

\begin{equation}    \mathbb{I}=\int_{-1}^0\rho(z^+_L,\mu)\,d\mu,\quad \mathbb{J}=\int_{-1}^0 \mu\rho(z^+_L,\mu)\,d\mu ,\label{eq:half_moments_left}
\end{equation}
then the Dirichlet boundary conditions inscribed on the left for the moments are
\begin{align}
    E_L&=E_r(z_L^+)\left(\mathbb{I} - \frac{3}{2}\mathbb{J}\right) + \frac{1}{8}T_L^4,\label{eq:mw_bc_energy_left}\\
    F_L &= 2E_r(z_L^+)\,\mathbb{J} + \frac{T_L^4}{2}, \label{eq:mw_bc_flux_left}
\end{align}

and for the inflow piece of the conditional equation, we would have 
\begin{equation}
    \rho(z_L,\mu) =
    \left\{
        \begin{array}{ccc}
            \rho_L(\mu) &\text{if}  & \mu > 0\\
            \\
         \dfrac{E_r(z^+_L)}{E_L}\rho(z^+_L,\mu) & \text{if} & \mu < 0 
        \end{array}\right.
        \label{eq:inflow_mw_conditional}
\end{equation}
with 
\begin{equation}
    \rho_L(\mu)=\frac{T_L^4-3\mu F_L}{2E_L},\label{eq:inflow_rho_formula}
\end{equation}
Now, for the right boundary $z_R$, we define analogous quantities 
\begin{equation}    \mathbb{K}=\int_{0}^{1}\rho(z^-_R,\mu)\,d\mu,\quad \mathbb{L}=\int_{0}^1 \mu\rho(z^-_R,\mu)\,d\mu ,\label{eq:half_moments_right}
\end{equation}

then we obtain for the right boundary the following Dirichlet boundary conditions,

\begin{align}
    E_R&= E_r(z_R^-)\left(\mathbb{K} + \frac{3}{2}\mathbb{L}\right) + \frac{1}{8}T_{0}^4 \label{eq:mw_bc_energy_right}\\
    F_R&=2E_r(z_R^-)\,\mathbb{L} - \frac{T_{0}^4}{2}. \label{eq:mw_bc_flux_right}   
\end{align}

and for the outflow piece of the conditional equation, we obtain
\begin{equation}
    \rho(z_R,\mu) =
    \left\{
        \begin{array}{ccc}
            \dfrac{E_r(z^-_R)}{E_R}\rho(z^-_R,\mu) &\text{if}  & \mu > 0\\
            \\
         \rho_R(\mu) & \text{if} & \mu < 0 
        \end{array}\right.
        \label{eq:outflow_mw_conditional}
\end{equation}

with 
\begin{equation}
    \rho_R(\mu)=\frac{T_0^4-3\mu F_R}{2E_R},\label{eq:outlow_rho_formula}
\end{equation}

Another two quantities that are computed for the evolution of $\rho$ are

\begin{equation}
    \eddington_L=\frac{E_r(z^+_L)}{E_L}\int_{-1}^0\mu^2\rho(z^+_L,\mu)\,d\mu+\int_0^1\mu^2\rho_L(\mu)\,d\mu, \label{eq:eddington_inflow}
\end{equation}
and
\begin{equation}
\eddington_R=\int_{-1}^0\mu^2\rho_R\,d\mu+\frac{E_r(z^-_R)}{E_R}\int_0^1\mu^2\rho(z_R^-,\mu)\,d\mu, \label{eq:eddington_outflow}
\end{equation}
At the discrete level we obtain  $\rho(z^+_L,\mu)$ and $\rho(z^-_R,\mu)$, by linear extrapolation from the adjacent cell centers, since these quantities are known only at cell centers, and $E_r(z^+_L)$, $E_r(z^-_R)$, are obtained by linear extrapolation from the two adjacent cell centres, with the slope limited relative to the boundary-cell value,
$E_r(z_L^+)=E_{r,1}+\tfrac12\phi\,(E_{r,1}-E_{r,2})$ with $\phi=\min\left(1,\,E_{r,1}/|E_{r,1}-E_{r,2}|\right)$ (and analogously at $z_R$), which guarantees $\tfrac12E_{r,1}\le E_r(z_L^+)\le\tfrac32E_{r,1}$, so the extrapolated value stays positive even when a front reaches the boundary, while reducing to plain linear extrapolation wherever $E_r$ changes by less than $100\%$ between the two cells.

The reader can easily verify that under this definition $\rho$ satisfies the discrete invariants at the boundary points. In here is where the importance of the double-Gauss quadrature $D_{N_{\mu}}$ comes into play, since by construction they allow us to compute accurately and consistenly $\mathbb{I}$, $\mathbb{J}$, $\mathbb{K}$, $\mathbb{L}$, $\eddington_L$ and $\eddington_R$ by restrictring the quadrature to each half of the interval $[-1,1]$.

In the diffusion limit, $\rho\to1/2$ and Eqs.~\eqref{eq:mw_bc_flux_left} and \eqref{eq:mw_bc_flux_right} reduce to $F_L=\frac12\bigl(T_L^4-E_r(z_L^+)\bigr)$ and $F_R=\frac12\bigl(E_r(z_R^-)-T_0^4\bigr)$, which are the Marshak boundary conditions. Since $F=O(\epsilon)$ in the interior, formally $E_r(z_L^+)\to T_L^4$ and $E_r(z_R^-)\to T_0^4$, consistent with the Dirichlet data used for the diffusion reference solution in the Marshak wave test, \cite{larsen1983asymptotic}\cite{habetler1975uniform}.

For the full derivation of $E_L,\,E_R,\,F_L$ and $F_R$ we refer the reader to Appendix \ref{app:mw_bc_derivation}.
\subsection{Reflective boundary conditions} \label{sec:refl_bc}
For the Su-Olson test problem (See Section \ref{sec:su_olson} we will need to impose reflecting boundary conditions on the left limit $z_L=0$  of the intensity $I$:

\begin{equation}
    I(z_L,\mu) =
    \left\{
        \begin{array}{ccc}
            I(z_L^+,-\mu) &\text{if}  & \mu > 0\\
            \\
         I(z^+_L,\mu) & \text{if} & \mu < 0 
        \end{array}\right.
\label{eq:bc_reflecting}
\end{equation}

For the right limit $z_R$, we will use the same Marshak wave boundary conditions with initial temperature $V_0=T_0^4$.

By a similar analysis of the previous section we arrive at,

\begin{equation}
    E_L=2E_r(z^+_L)\mathbb{I}
\end{equation}

\begin{equation}
    F_L=0
\end{equation}
and
\begin{equation}
    \rho(z_L,\mu) =\rho(z^+_L,-|\mu|)/(2\mathbb{I}) 
        \label{eq:inflow_reflec_conditional}
\end{equation}

Of course we use extrapolation to compute the values of $E_r(z^+_L)$ and $\rho(z^+_L,\mu)$ for $\mu<0$.

For the right limit $z_R$, the reflecting boundary condition reads:
\begin{equation}
    I(z_R,\mu) =
    \left\{
        \begin{array}{ccc}
            I(z_R^-,\mu) &\text{if}  & \mu > 0\\
            \\
         I(z^-_R,-\mu) & \text{if} & \mu < 0 
        \end{array}\right.
\label{eq:bc_reflecting}
\end{equation}

And a similar analysis leads to 

\begin{equation}
    E_R=2E_r(z^-_R)\mathbb{K}
\end{equation}

\begin{equation}
    F_R=0
\end{equation}
and 

\begin{equation}
    \rho(z_R,\mu) =\rho(z^-_R,|\mu|)/(2\mathbb{K}).
        \label{eq:inflow_reflec_conditional}
\end{equation}

\subsection{Discrete energy conservation}
Conservation of total energy is an important property of the system; our discretization of the moment system enforces it by construction.
\begin{thm}[Conservation of discrete energy]\label{thm:energy_conservation}
Let us define at time $n$ the discrete energy of the system as 
\begin{equation}
    \mathbb{E}^{(n)}=\sum_{j=1}^{N_z}U_j^{(n)}\Delta z
\end{equation}
where $U^{(n)}_j=E_{r,j}^{(n)}+C_vT_j^{(n)}$. Then for all $n$,
\begin{equation}
    \mathbb{E}^{(n+1)}=\mathbb{E}^{(n)}-\frac{\Delta t}{\epsilon}\left(F^{(n+1)}_{N_z+1/2}-F^{(n+1)}_{1/2}\right);
\end{equation}
in particular, $\mathbb{E}^{(n+1)}=\mathbb{E}^{(n)}$ for periodic or zero-flux boundary conditions.
\end{thm}
\begin{proof}
Adding Eqs.~\eqref{eq:discretized_energy} and \eqref{eq:discretized_mat_temp}, and defining $U^{n+1}_j=E_{r,j}^{(n+1)}+C_vT_j^{(n+1)}$, we obtain

\begin{equation*}
    \frac{U_j^{(n+1)}-U_j^{(n)}}{\Delta t}+\frac{1}{\epsilon}\frac{F^{(n+1)}_{j+1/2}-F^{(n+1)}_{j-1/2}}{\Delta z} = 0,
\end{equation*}

which is equivalent to 

\begin{equation}
    U_j^{(n+1)}=U_j^{(n)}-\frac{\Delta t}{\epsilon\Delta z}[F^{(n+1)}_{j+1/2}-F^{(n+1)}_{j-1/2}],
\end{equation}

Now computing the discrete integral in physical space $z$, we arrive at
\begin{align*}
                        \mathbb{E}^{(n+1)}&=\sum_{j=1}^{N_z}U_j^{(n+1)}\Delta z\\
                                         &= \sum_{j=1}^{N_z}U_j^{(n)}\Delta z-\frac{\Delta t}{\epsilon}\sum_{j=1}^{N_z}[F_{j+1/2}^{(n+1)}-F_{j-1/2}^{(n+1)}]\\
                                        &= \sum_{j=1}^{N_z}U_j^{(n)}\Delta z-\frac{\Delta t}{\epsilon}\left[\sum_{j=1}^{N_z}F_{j+1/2}^{(n+1)}-\sum_{j=1}^{N_z}F_{j-1/2}^{(n+1)}\right]\\
                                        &= \sum_{j=1}^{N_z}U_j^{(n)}\Delta z-\frac{\Delta t}{\epsilon}\left[\sum_{j=1}^{N_z}F_{j+1/2}^{(n+1)}-\sum_{j=0}^{N_z-1}F_{j+1/2}^{(n+1)}\right]\\
                                        &= \sum_{j=1}^{N_z}U_j^{(n)}\Delta z-\frac{\Delta t}{\epsilon}\left[\sum_{j=1}^{N_z-1}F_{j+1/2}^{(n+1)}-\sum_{j=1}^{N_z-1}F_{j+1/2}^{(n+1)}+F_{N_z+1/2}^{(n+1)}-F_{1/2}^{(n+1)}\right]\\
                                        &= \sum_{j=1}^{N_z}U_j^{(n)}\Delta z-\frac{\Delta t}{\epsilon}\left[F_{N_z+1/2}^{(n+1)}-F_{1/2}^{(n+1)}\right]\\
                                        &=\mathbb{E}^{(n)}-\frac{\Delta t}{\epsilon}\left[F_{N_z+1/2}^{(n+1)}-F_{1/2}^{(n+1)}\right].
\end{align*}
For periodic boundaries $F_{N_z+1/2}=F_{1/2}$, and for zero-flux boundaries both vanish, so $\mathbb{E}^{(n+1)}=\mathbb{E}^{(n)}$.
\end{proof}

\subsection{AP property proof}
\label{sec:AP_property}
An important property of the proposed discrete formulation is that it satisfies a discrete version of the AP property, and we can show, using the following results, that as $\epsilon\to 0$ our scheme for the conditional formulation reduces to a consistent discretization of the nonlinear diffusion equation~\eqref{eq:non_linear_diffusion}.
\begin{thm}[AP property for the conditional radiation intensity and Eddington factor]\label{thm:AP_rho_edd}
Let $\Delta t$ and $\Delta z$ be fixed, $N_{\mu}\geq 2$, $\sigma_j\geq\sigma_{\min}>0$ and $T_j^{(n+1)}\geq T_{\min}>0$ uniformly in $\epsilon$, and assume that $E_{r,j}^{(n+1)}$, $\Sigma_j^{m,(n+1)}$ and $\Gamma_j^{m,(n+1)}$ remain bounded as $\epsilon\to0$. Then
    \begin{equation}
        \lim_{\epsilon\to 0}(\rho_j^m)^{(n+1)}=\frac{1}{2}
    \end{equation}
which in turn implies, 
    \begin{equation}
        \lim_{\epsilon\to 0}\eddington_j^{(n+1)}=\frac{1}{3}.
    \end{equation}
\end{thm}

    \begin{proof}

    Using the semi-Lagrangian update \eqref{eq:rho_update}, we obtain
\begin{align*}
    \lim_{\epsilon\to 0}(\rho_j^m)^{(n+1)}&= \lim_{\epsilon\to 0}\frac{2\epsilon^2E_{r,j}^{(n+1)}\mathcal{I}_h[\rho^{m,(n)}](z_j-\mu_m\Delta t/\epsilon) + \Delta t\sigma_j^{(n+1)}(T_j^{(n+1)})^4+3\epsilon\mu_m\Delta t\Sigma_j^{m,(n+1)}}{2\epsilon^2E_{r,j}^{(n+1)} + 2\Delta t \sigma_j^{(n+1)}(T_j^{(n+1)})^4 + 2\epsilon\Delta t\Gamma_j^{m,(n+1)}}\\
     &=  \frac{\Delta t \sigma_j^{(n+1)}(T_j^{(n+1)})^4}{2 \Delta t \sigma_j^{(n+1)}(T_j^{(n+1)})^4}\\
     &=\frac{1}{2}.
\end{align*}
Here we used $\lim_{\epsilon\to 0}\epsilon^2\mathcal{I}_h[\rho^{m,(n)}](z_j-\mu_m\Delta t/\epsilon)=0$, which holds because the interpolant is bounded: with $\Lambda$ its Lebesgue constant ($\Lambda=1$ for linear interpolation),
\begin{equation}
    |\mathcal{I}_h[\rho^{m,(n)}](z_j-\mu_m\Delta t/\epsilon)|\leq\Lambda\max\left\{\max_{1\leq k\leq N_z}|\rho^{(n)}_{k}|,|\rho^{(n)}_L|,|\rho^{(n)}_R|\right\},
\end{equation}
where $\rho_L$ and $\rho_R$ are the boundary values used when the departure point leaves the domain (bounded provided $E_L,E_R>0$). Taking the limit and using the exactness of the quadrature, we arrive at
\begin{equation*}
    \lim_{\epsilon\to 0} \eddington_j^{(n+1)} = \sum_{m=1}^{2N_{\mu}}w_m\mu_m^2 \left[\lim_{\epsilon\to 0}(\rho_j^m)^{(n+1)}\right]= \frac{1}{2}\sum_{m=1}^{2N_{\mu}}w_m\mu_m^2=\frac{1}{3}.
\end{equation*}
Finally, the invariance projection does not alter this limit. Equation~\eqref{eq:rho_update} gives the provisional update $\bm\rho_j^{*}$, and $\bm\rho_j^{(n+1)}=\bm\rho_j^{(n)}+\Pi(\bm\rho_j^{*}-\bm\rho_j^{(n)})$. As $\epsilon\to0$, $\bm\rho_j^{*}\to\frac12\bm1$; since both $\frac12\bm1$ and $\bm\rho_j^{(n)}$ satisfy the discrete invariants, $\frac12\bm1-\bm\rho_j^{(n)}\in\ker\mathbf{C}$ and $\Pi$ leaves it unchanged, so $\bm\rho_j^{(n+1)}\to\frac12\bm1$.
\end{proof}

The discrete Eddington factor is also bounded at finite $\epsilon$ whenever the reconstructed intensity is non-negative.
\begin{lem}\label{lem:edd_bounds}
Let $E_{r,j}>0$, and let $I^m_j=E_{r,j}\rho^m_j+\frac32\mu_mF_j\geq0$ for all $m$, for some $F_j$ (e.g., $F_j=\frac12(F_{j-1/2}+F_{j+1/2})$). Then $0\leq\eddington_j\leq1$.
\end{lem}
\begin{proof}
Since $\sum_m w_m\mu_m=\sum_m w_m\mu_m^3=0$ and $\langle\bm1,\bm\rho_j\rangle_{S_{2N_\mu}}=1$, we have $\sum_mw_mI^m_j=E_{r,j}$ and $\eddington_j=\sum_mw_m\mu_m^2I^m_j\big/\sum_mw_mI^m_j$, a weighted average of $\mu_m^2\in[0,1]$ with non-negative weights.
\end{proof}

% \begin{cor}
% $\eddington^{(n)}_j$ remains positive for all $1\leq j\leq N_z$ and time steps $n$ 
% \end{cor}
% \begin{proof}
%     By contradiction let us assume that there exists a $j_0$ , $1\leq j_0\leq N_z$ and $n_0\in \mathbb{N}_+$, such that 
%     \begin{equation}
%         \eddington^{(n_0)}_{j_0}\leq 0,
%     \end{equation}
%     however Theorem \ref{thm:AP_rho_edd} tells us that $\lim_{\epsilon\to 0}\eddington_j^{(n_0)}=1/3$ which is absurd, since the inequality above should hold.
% \end{proof}

\begin{thm}\label{thm:ap_diff}
For fixed $\Delta t$ and $\Delta z$ and $N_\mu\geq2$, assume the hypotheses of Theorem~\ref{thm:AP_rho_edd} hold at every time level up to $n+1$, that $T^{(n)}$ and $F^{(n)}$ are bounded uniformly in $\epsilon$, and that the outer iteration of Section~\ref{sec:full_method} has converged. Then, as $\epsilon\to0$, the solution of \eqref{eq:discretized_energy}--\eqref{eq:discretized_mat_temp} formally satisfies $E_{r,j}^{(n+1)}=(T_j^{(n+1)})^4$ and the backward-Euler, cell-centered finite-volume discretization \eqref{eq:limit_scheme_diff} of the nonlinear diffusion equation \eqref{eq:non_linear_diffusion} with harmonic-mean face opacity, up to a residual of order $O(\epsilon^2)$. For $n=0$ this requires well-prepared data, $E_r^{(0)}=(T^{(0)})^4$ and $F^{(0)}=O(\epsilon)$.\end{thm}

\begin{proof}

Recall the moment--temperature discretization \eqref{eq:discretized_energy}--\eqref{eq:discretized_mat_temp}, where $\tilde{\sigma}_{j+1/2}$ is the harmonic average of $\sigma_j$ and $\sigma_{j+1}$. Adding the energy and temperature equations, we obtain
\begin{equation*}
    \frac{E_{r,j}^{(n+1)}-E_{r,j}^{(n)}}{\Delta t}+\frac{1}{\epsilon}\frac{F^{(n+1)}_{j+1/2}-F^{(n+1)}_{j-1/2}}{\Delta z}=-C_v\frac{T_j^{(n+1)}-T_j^{(n)}}{\Delta t}. 
\end{equation*}

This is equivalent to
\begin{equation*}
    \frac{E_{r,j}^{(n+1)}-E_{r,j}^{(n)}}{\Delta t}+C_v\frac{T_j^{(n+1)}-T_j^{(n)}}{\Delta t}+\frac{1}{\epsilon}\frac{F^{(n+1)}_{j+1/2}-F^{(n+1)}_{j-1/2}}{\Delta z}=0 
\end{equation*}

From the flux equation,
\begin{equation*}
    F_{j+1/2}^{(n+1)}=-\frac{\epsilon}{\tilde{\sigma}_{j+1/2}}\frac{1}{\Delta z}\left[\eddington^{(n+1)}_{j+1}E^{(n+1)}_{r,j+1}-\eddington^{(n+1)}_{j}E^{(n+1)}_{r,j}\right]-\frac{\epsilon^2}{\tilde{\sigma}_{j+1/2}}\bm{k}_{j+1/2}
\end{equation*}
where

\begin{equation*}
    \bm{k}_{j+1/2}=\frac{F^{(n+1)}_{j+1/2}-F^{(n)}_{j+1/2}}{\Delta t}
\end{equation*}
and substituting this into the energy equation, we obtain
\begin{align*}
    &\frac{E_{r,j}^{(n+1)}-E_{r,j}^{(n)}}{\Delta t}+C_v\frac{T_j^{(n+1)}-T_j^{(n)}}{\Delta t}\\
    &+\frac{1}{\epsilon\Delta z}\left[-\frac{\epsilon}{\tilde{\sigma}_{j+1/2}}\frac{\eddington^{(n+1)}_{j+1}E_{r,j+1}^{(n+1)}-\eddington_j^{(n+1)}E_{r,j}^{(n+1)}}{\Delta z}\right.\\
    &\left.+\frac{\epsilon}{\tilde{\sigma}_{j-1/2}}\frac{\eddington^{(n+1)}_{j}E_{r,j}^{(n+1)}-\eddington_{j-1}^{(n+1)}E_{r,j-1}^{(n+1)}}{\Delta z}-\frac{\epsilon^2}{\tilde{\sigma}_{j+1/2}}\bm{k}_{j+1/2}+\frac{\epsilon^2}{\tilde{\sigma}_{j-1/2}}\bm{k}_{j-1/2}\right]=0,
\end{align*}
which is equivalent to
\begin{align}
    &\frac{E_{r,j}^{(n+1)}-E_{r,j}^{(n)}}{\Delta t}+C_v\frac{T_j^{(n+1)}-T_j^{(n)}}{\Delta t}\nonumber\\
    &-\frac{1}{\Delta z}\left[\frac{1}{\tilde{\sigma}_{j+1/2}}\frac{\eddington^{(n+1)}_{j+1}E_{r,j+1}^{(n+1)}-\eddington_j^{(n+1)}E_{r,j}^{(n+1)}}{\Delta z}-\frac{1}{\tilde{\sigma}_{j-1/2}}\frac{\eddington^{(n+1)}_{j}E_{r,j}^{(n+1)}-\eddington_{j-1}^{(n+1)}E_{r,j-1}^{(n+1)}}{\Delta z}\right]\nonumber\\
    &-\frac{\epsilon}{\Delta z}\left[\frac{\bm{k}_{j+1/2}}{\tilde{\sigma}_{j+1/2}}-\frac{\bm{k}_{j-1/2}}{\tilde{\sigma}_{j-1/2}}\right]=0.\label{eq:ap_diff_expanded}
\end{align}
Now take $\epsilon\to 0$. Each deviation from the limit scheme is $O(\epsilon^2)$:
\begin{itemize}
    \item The temperature equation \eqref{eq:discretized_mat_temp} gives exactly $E_{r,j}^{(n+1)}-(T_j^{(n+1)})^4=\epsilon^2C_v(T_j^{(n+1)}-T_j^{(n)})/(\sigma_j\Delta t)=O(\epsilon^2)$; here $T_j^{(n+1)}\leq\max(T_j^{(n)},(E_{r,j}^{(n+1)})^{1/4})$ is bounded, since $T_j^{(n+1)}>T_j^{(n)}$ forces $E_{r,j}^{(n+1)}>(T_j^{(n+1)})^4$. The same identity at the previous step gives $E_{r,j}^{(n)}-(T_j^{(n)})^4=O(\epsilon^2)$ for $n\geq1$ ($=0$ for $n=0$ with well-prepared data).
    
    \item The flux equation \eqref{eq:discretized_flux} gives $F_{j+1/2}^{(n+1)}=O(\epsilon)$ for any bounded $F^{(n)}_{j+1/2}$. Hence $\bm{k}_{j+1/2}=O(\epsilon)$ for $n\geq1$ (and for $n=0$ when $F^{(0)}=O(\epsilon)$, e.g.\ $F^{(0)}=0$), so the last term of \eqref{eq:ap_diff_expanded}, $-\frac{\epsilon}{\Delta z}\left[\bm{k}_{j+1/2}/\tilde{\sigma}_{j+1/2}-\bm{k}_{j-1/2}/\tilde{\sigma}_{j-1/2}\right]$, is $O(\epsilon^2)$.
    \item By Theorem~\ref{thm:AP_rho_edd}, $\eddington_j\to1/3$, and the rate is again $O(\epsilon^2)$. Using $F=O(\epsilon)$ in $\Sigma_j^m$ and $\Gamma_j^m$, expanding \eqref{eq:rho_update} in $\epsilon$ gives for the provisional $\bm\rho_j^{*}$
    \begin{equation}
        (\rho_j^m)^{(*)}=\frac12+\frac{\epsilon\mu_m}{2\sigma_j(T_j^{(n+1)})^4}\left(3\,\mathcal{I}_h\left[\Delta_{j+1/2}(\eddington E_r)^{(n+1)}\right](z_j)-\mathcal{I}_h\left[\Delta_{j+1/2}E_r^{(n+1)}\right](z_j)\right)+O(\epsilon^2).\label{eq:rho_part_ap}
    \end{equation}

  Now we are interested in the asymptotic behavior of $\bm \rho^{(n+1)}$, which is actually computed from,
  \begin{equation*}
      \bm\rho_j^{(n+1)}=\bm\rho_j^{(n)}+\Pi(\bm\rho^{*}-\bm\rho_j^{(n)})=(I-\Pi)\bm\rho_j^{(n)}+\Pi\bm\rho_j^{*},
  \end{equation*}
  where $I$ is the $2N_{\mu}\times2N_{\mu}$ identity matrix.  By using \eqref{eq:nice_proj_formula}, \eqref{eq:rho_part_ap}, the $O(1)$ and $O(\epsilon)$ terms vanish,  and we can see that $\Pi\bm\rho^{*}=O(\epsilon^2)$. On the other hand since $\bm\rho^{(n)}$ already preserves invariants it can be easily seen that $[(I-\Pi)\bm\rho_j^{(n)}]^m=1/2$. Hence $(\rho_j^m)^{(n+1)}=1/2+O(\epsilon^2)$ and trivially we obtain Hence $\eddington_j^{(n+1)}=1/3+O(\epsilon^2)$. The expansion is asymptotic for $\epsilon^2E_{r,j}\ll\Delta t\,\sigma_j(T_j^{(n+1)})^4$.
\end{itemize}

In the limit, $T_j$ therefore satisfies

\begin{equation}
    \frac{(T_j^{(n+1)})^4-(T_j^{(n)})^4}{\Delta t}+C_v\frac{T_j^{(n+1)}-T_j^{(n)}}{\Delta t}-\frac{1}{\Delta z}\left[\frac{1}{3\tilde{\sigma}_{j+1/2}}\frac{(T_{j+1}^{(n+1)})^4-(T_j^{(n+1)})^4}{\Delta z}-\frac{1}{3\tilde{\sigma}_{j-1/2}}\frac{(T_{j}^{(n+1)})^4-(T_{j-1}^{(n+1)})^4}{\Delta z}\right]=0
    \label{eq:limit_scheme_diff}
\end{equation}
which is the backward-Euler, cell-centered finite-volume discretization of \eqref{eq:non_linear_diffusion} with harmonic-mean face opacity. 

Equivalently, with $U_j=E_{r,j}+C_vT_j=(T_j)^4+C_vT_j$ in this limit, the scheme reads
\begin{equation*}
    \frac{U_j^{(n+1)}-U_j^{(n)}}{\Delta t}-\frac{1}{\Delta z}\left[\frac{1}{3\tilde{\sigma}_{j+1/2}}\frac{(T_{j+1}^{(n+1)})^4-(T_j^{(n+1)})^4}{\Delta z}-\frac{1}{3\tilde{\sigma}_{j-1/2}}\frac{(T_{j}^{(n+1)})^4-(T_{j-1}^{(n+1)})^4}{\Delta z}\right]=0
\end{equation*}

\end{proof}

%% file: Sections/sec_experiments.tex
\section{Numerical experiments}
\label{sec:num_experiments}
In this section, the proposed discretization and solver along with their efficacy, are demonstrated on a series of canonical test problems with increasing complexity. The values of each physical parameter, namely $C_v$, $\sigma$ and $\epsilon$ will be described at the beginning of each test. 

The outer and inner iterations use a residual-based, relative stopping criterion of the form:
\begin{equation}
    \|\bm V^{(s+1)}-\bm V^{(s)}\|_2<\delta_{\mathrm{tol}}\|\bm V^{(1)}-\bm V^{(0)}\|_2
\end{equation}

where $\bm V=(\bm \rho,\bm E,\bm T)$ and 

\begin{equation}
    \left\|\bm V\right\|_2^2= \Delta z\left[\sum_{j=1}^{N_z} \langle\bm\rho_j,\bm\rho_j\rangle_{D_{N_{\mu}}}+\bm E\cdot \bm E+\bm T\cdot \bm T\right],
\end{equation}
superscripts indicate the iteration index, and $\bm V^{(0)}$ is the initial guess on entry iteration, $\delta_{\mathrm{tol}}=10^{-12}$.  For the Moment-Temperature system is solved iteratively to a residual-based relative stopping criterion of $10^{-12}$, for the inner iteration of course $\bm V=(\bm E, \bm T)$ and $\|V\|^2_2=\bm E\cdot\bm E+\bm T\cdot \bm T$. The local, nonlinear elimination step is solved using SciPy {\tt newton's} routine with a tolerance of $10^{-12}$. Just as mentioned in Section \ref{sec:limiter} the tolerance for the limiter to be activated is $\delta_{\mathrm{lim}}=10^{-8}$, and for all experiments $\theta=2$, except for the multi-material interface problem (See \ref{sec:multimaterial} below) where we impose the more restrictrive $\theta=1$.

\subsection{Convergence: Free-streaming}

We start with a problem with periodic boundary conditions in the free-streaming regime, we set $\sigma\equiv 0$, $C_v=1$ and $\epsilon=1$. We are solving $z\in [0,2\pi]$. The initial intensity is $I(z,\mu,0)=1+0.2\sin(z)$. The method of characteristics we know that the exact solution is $I(z,\mu,t)=1+0.2\sin(z-\mu t)$. Then for the conditional formulation, this gives the following exact solutions, 

\begin{equation}
   E_r(z,t)=\begin{cases}
       2+0.4\sin z\sin t/t,& t\neq 0\\
       2+0.4\sin z         & t = 0,
   \end{cases}
\end{equation}
\begin{equation}
    F(z,t)=\begin{cases}
    0.4\cos z\, [t\cos t -\sin t]/t^2,&t\neq 0\\
    0                               &t=0
    \end{cases}
\end{equation}
and
\begin{equation}
    \rho(z,\mu,t)=\frac{I(z,\mu,t)-\frac{3}{2}\mu F(z,t)}{E_r(z,t)}.
\end{equation}
At $t=0$, this gives the initial data
\begin{equation}
    \rho(z,\mu,0)=\frac{1}{2},
\end{equation}
\begin{equation}
    E_r(z,0)=2+0.4\sin z,
\end{equation}
and 
\begin{equation}
    F(z,0)=0.
\end{equation}

Since $\sigma=0$, the moment and conditional equations decouple from $T$, so this test checks the transport discretization and the coupling between the semi-Lagrangian and moment solves. We measure the $L^2$ errors in $\rho$, $E_r$, using the following norms:

\begin{equation}
    \|\bE\|_{L^2([0,L])}=\sqrt{\Delta z\sum_{j=1}^{N_z}E_j^2},
\end{equation}

and, for $\rho$,
\begin{equation}
    \|\rho\|_{L^2([0,L]\times[-1,1])}=\sqrt{\sum_{m=1}^{2N_{\mu}}w_m\|\rho^m\|^2_{L^2(z)}}.
\end{equation}

Owing to the fact that since $\sigma=0$, the harmonic-mean in our solver is ill-defined, then we switch to the arithmetic mean, which will let our code run as expected. 

First we will test the special accurracy in the $L^2$-norm against the exact solutions, we will fix, $2N_{\mu}=10$, $\Delta t =10^{-5}$, and we compute the solution up to final time $t_{final}=0.05$. Since we do not get any instabilities in this smooth problem, we do not apply the limiting procedure in the $\partial E_r/\partial z$ term.The results can be seen in Table \ref{tab:convergence_space_z_free_streaming}. We obtain the expected order of convergence $2$ for the moment system, and around $1.8$ for the conditional distribution $\rho$, this is expected since we are using linear reconstruction for the Semi-Lagrangian piece in our method. 

\begin{table}[!htbp]
  \centering
  \begin{tabular}{c |c c |c c }
    \hline
    $N_z$ & $L^2\text{ error }E_r$ & order & $L^2 \text{ error }\rho$& order \\
    \hline
    20  & 2.36e-06 & --- & 9.44e-07 & --- \\
    30  & 1.02e-06 & 2.07 & 4.48e-07 & 1.84 \\
    40  & 5.48e-07 & 2.16 & 2.65e-07 & 1.82 \\
    50  & 3.29e-07 & 2.28 & 1.77e-07 & 1.82 \\
    60  & 2.11e-07 & 2.45 & 1.27e-07 & 1.83 \\
    \hline
  \end{tabular}
  \caption{Free-streaming ($\sigma=0$) convergence study in physical space $z$, periodic boundary conditions,  number of quadrature points in angle space $N_\mu=10$, $\epsilon=1.0$, $C_v=1.0$, $t_{final}=0.05$. $\Delta t=10^{-5}$.}
  \label{tab:convergence_space_z_free_streaming}
\end{table}
For the convergence in time, we fix $N_z=100$ and $2N_\mu=10$. We refine $\Delta t$ subsequently, we evolve the equation up to $t_{final}=0.05$. We summarize the results in Table \ref{tab:convergence_time_streaming_free}. We can see that as expected we obtain first order of convergence since we are using Backward Euler.

\begin{table}[!htbp]
  \centering
  \begin{tabular}{c |c c |c c}
    \hline
    $\Delta t$ & $L^2\text{ error }E_r$ & order & $L^2 \text{ error }\rho$& order \\
    \hline
    5.00e-02  & 4.06e-03 & --- & 1.15e-03 & --- \\
    2.50e-02  & 2.05e-03 & 0.98 & 4.79e-04 & 1.26 \\
    1.25e-02  & 1.02e-03 & 1.01 & 1.72e-04 & 1.48 \\
    \hline
  \end{tabular}
  \caption{ Free-streaming ($\sigma=0$) convergence study in time $t$, periodic boundary conditions, number of physical space cells $N_z=100 $, number of quadrature points in angle space $2N_\mu=10$, $\epsilon=1.0$, $C_v=1.0$, $t_{final}=0.05$.}
  \label{tab:convergence_time_streaming_free}
\end{table}
For our final test in this subsection we want to see the convergence in angle as we increase $N_{\mu}$. We will fix $N_z=100$, $\Delta t= 0.1\Delta z^2$, and we evolve time up to time $t_{final}=10$ to let our numerical solution accumulate numerical error and be able to perceive any differences on the error. Table \ref{tab:convergence_angle_streaming_free_mu} summarize our results, we can see that as $N_{\mu}$ increases the convergence rates climbs, this is expected since the convergence is expected to be spectral in angle.  

\begin{table}[htbp]
  \centering
  \begin{tabular}{c| c c| c c}
    \hline    
    $2N_\mu$ & $L^2\text{ error }E_r$ & order & $L^2 \text{ error }\rho$& order \\
    \hline
    2  & 2.39e-01 & --- & 2.83e-01 & --- \\
    4  & 1.38e-01 & 0.79 & 1.85e-01 & 0.61 \\
    6  & 6.30e-02 & 1.94 & 6.55e-02 & 2.56 \\
    8  & 6.97e-03 & 7.65 & 2.84e-02 & 2.90 \\
    \hline
  \end{tabular}
  \caption{Free-streaming ($\sigma=0$) convergence study in angle $\mu$, periodic boundary conditions, number of physical space cells $N_z=100$, $\epsilon=1.0$, $C_v=1.0$, $t_{final}=10$. $\Delta t = 0.1\Delta z ^2$.}
  \label{tab:convergence_angle_streaming_free_mu}
\end{table}

\subsection{Coupling to the material equation: Conservation and the AP property}

This example is designed to  test the AP property (See Theorems \ref{thm:AP_rho_edd} and \ref{thm:ap_diff}) and the order of accuracy of the method when coupling the material energy equation ($\sigma>0$).  The test starts with an equilibrium initial data set.   
\begin{align}
    \rho(z,\mu,0)&=\frac{1}{2},\\
    T(z,0)       &= 1+0.2\sin(z),\\
    E_r(z,0)     &= T(z,0)^4,\\
    F(z,0)       &= 0.0
\end{align}

The computation region is set $[0,2\pi]$ with periodic boundary conditions. The problem parameters are $\sigma=1$, $C_v=1$. A similar test can be found in \cite{fu2022asymptotic}. 

\begin{figure}[t!]
\begin{minipage}[b]{0.47\linewidth}
\caption{$L^2$ error between $T_{\mathrm{diff}}$ and $T(\epsilon)$ with fixed $N_z=100$, $2N_{\mu}=10$ at $t_{final}=0.1$.}
\label{fig:AP_Temp}
\includegraphics[width=\textwidth]{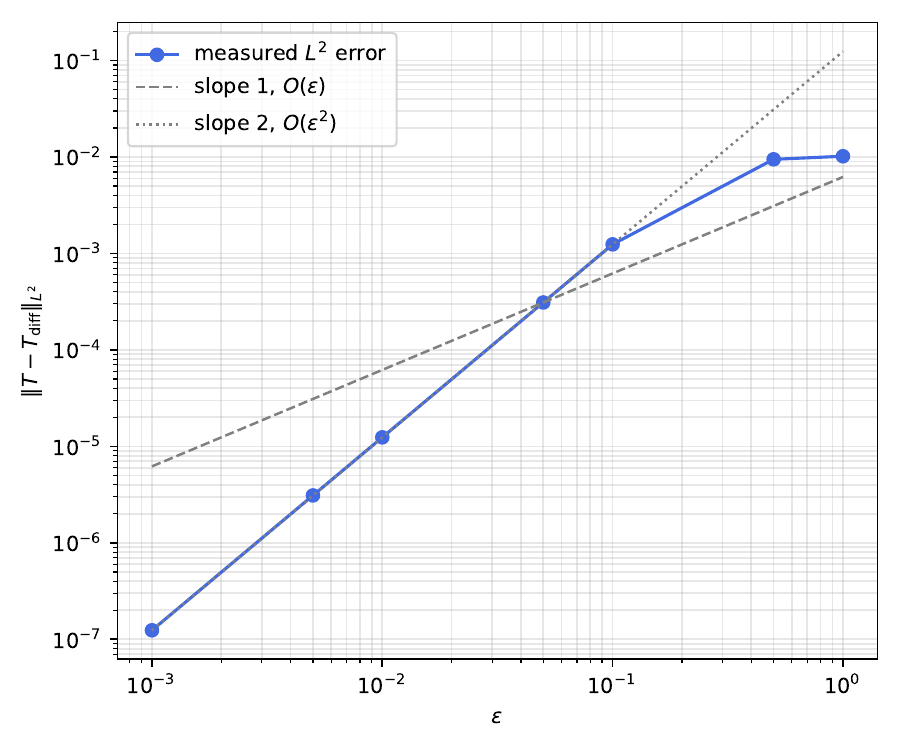}
\end{minipage}
\begin{minipage}[b]{0.05\linewidth}
\end{minipage}
\begin{minipage}[b]{0.47\linewidth}
\caption{$L^2$ error between $\eddington$ and $1/3$ with fixed $N_z=100$, $2N_{\mu}=10$ at $t_{final}=0.1$.}
\includegraphics[width=\textwidth]{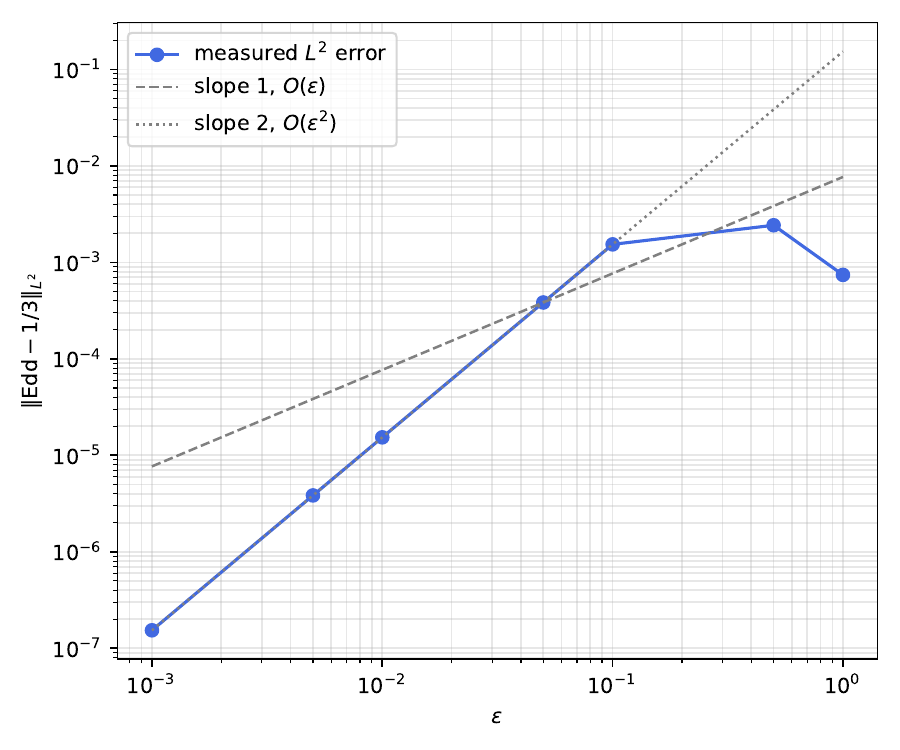}
\label{fig:AP_Edd}
\end{minipage}
\end{figure}

In this test $N_z=100$, $D_{N_{\mu}}$ discretization we fix $2N_{\mu}=10$ and we evolve up to final time $t_{final}=0.1$. We are not activating the limiting procedure on $\partial E_r/\partial z$ since for this smooth problems there is no instabilities coming from this term. Since we are testing the behaviour of the numerical scheme when $\epsilon$ vanishes, $\Delta t =0.1\Delta z^2$. To illustrate Theorems \ref{thm:ap_diff}, we solve the nonlinear diffusion equation using the method \eqref{eq:limit_scheme_diff} to obtain $T_{\mathrm{diff}}$ a $\mathbb{E}_{\mathrm{diff}}=\|T_{\mathrm{diff}}-T\|_{L^2}$ as a function of $\epsilon$ in Figure \ref{fig:AP_Temp}. We can see that as $\epsilon$ decreases so does $\mathbb{E}_{\mathrm{diff}}$, which shows the AP property of the numerical scheme. For $\epsilon\leq0.1$ the error decreases as $O(\epsilon^2)$; for $\epsilon\geq0.5$ it levels off, since there the problem is not yet in the asymptotic regime. The $O(\epsilon^2)$ rate is expected. Because $\Delta t$ and $\Delta z$ are fixed and $T_{\mathrm{diff}}$ is computed on the same grid, $\mathbb{E}_{\mathrm{diff}}$ measures only the distance between the scheme and its limit \eqref{eq:limit_scheme_diff}, and every term in that distance is $O(\epsilon^2)$ and the proof of Theorem~\ref{thm:ap_diff} shows that the conditional solution satisfies the limit scheme up to an $O(\epsilon^2)$ residual; since the limit scheme is stable (its Jacobian is invertible), the distance is also $O(\epsilon^2)$. The fixed-$\Delta t$ argument covers $\epsilon^2\ll\sigma\Delta t$; for larger $\epsilon$ the scheme resolves the $\epsilon^2/\sigma$ time scale, and the same $O(\epsilon^2)$ rate is the continuous diffusion-limit rate. The boundaries are periodic, so there is no boundary layer, and the initial data are well prepared ($\rho=1/2$, $E_r=T^4$), so the initial layer in $F$ contributes only $O(\epsilon^2)$ to $E_r$ and $T$. To validate Theorem \ref{thm:AP_rho_edd} with the same parameters we obtain in Figure \ref{fig:AP_Edd}, that as $\epsilon$ goes to $0$ the  $\eddington$ goes to $1/3$ with order $O(\epsilon^2)$.

\begin{figure}[t!]
    \centering
        \caption{Convergence of the Eddington factor $\eddington$. As $\epsilon$ goes to $0$, $\eddington$ goes to $1/3$. Fixed $N_z=100$, $2N_{\mu}=10$ at $t_{final}=0.1$.}
    \includegraphics[width=0.47\linewidth]{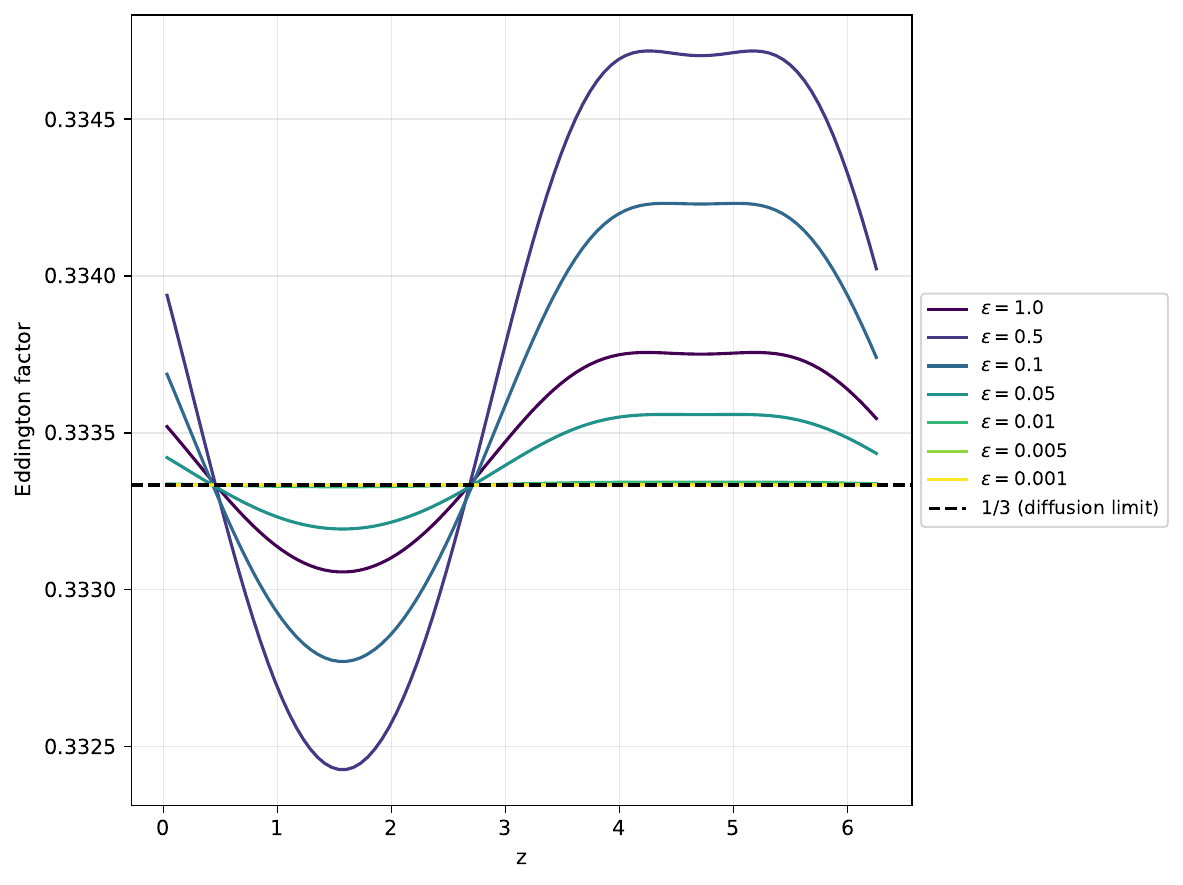}

    \label{fig:Edd_eps}
\end{figure}

For illustrative purposes, we show in Figure \ref{fig:Edd_eps} for the same parameters as before, we see how $\eddington$ goes to $1/3$ as $\epsilon$ decreases.

\begin{figure}
    \centering
    \caption{Absolute error of the energy $U$. $N_z=100$, $2N_{\mu}=10$, Final time $t_{final}=1.0$. For different values of $\epsilon$.}
    \includegraphics[width=0.5\linewidth]{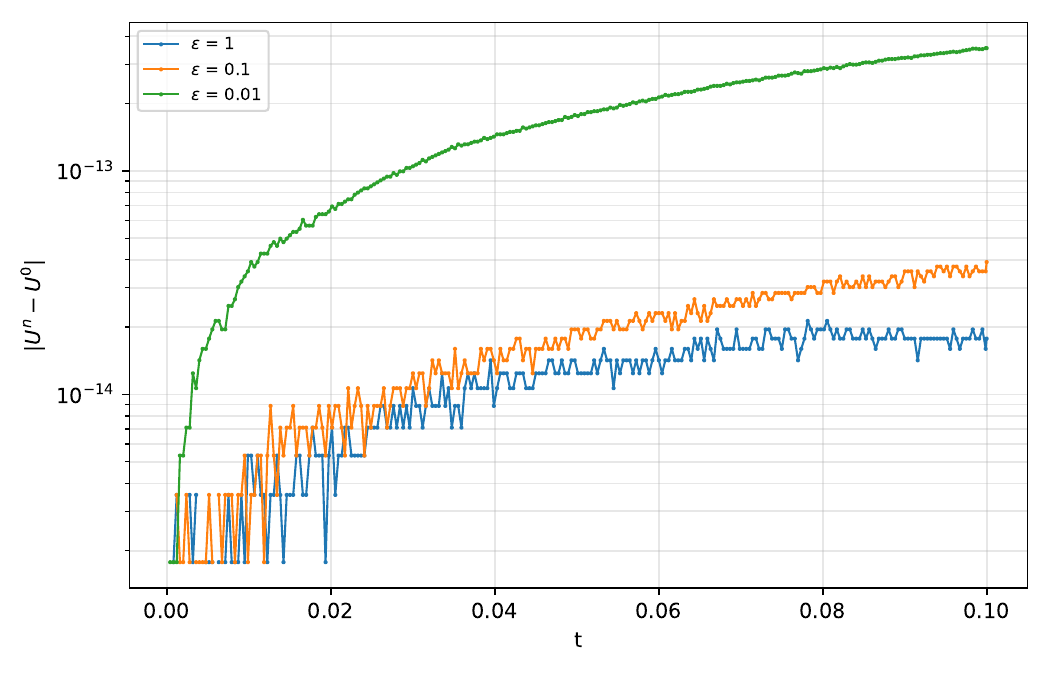}
    \label{fig:conservation_test}
\end{figure}

Another test that we need to perform is to verify Theorem \ref{thm:energy_conservation}. The total discrete energy is $\Delta z\sum_{j=1}^{N_z}U_j=\Delta z\sum_{j=1}^{N_z}(E_{r,j}+C_v T_j)$. Figure \ref{fig:conservation_test} show how well the proposed method conserves the energy for $\epsilon=1.0,\,0.1$ and $0.01$, final time $t_f=0.1$, $N_z=100$, $2N_{\mu}=10$. As we can see the energy conserved almost to machine precision for all values of $\epsilon$.

To conclude we test the order of our numerical scheme in space $z$. With our Initial data. We compute the error using a reference solution with $N_z=1280$, we set $2N_{\mu}=10$, and just as before $\Delta t = 0.1(\Delta z)^2$ and we evolve up to final time $t_{final}=0.1$ and we test $\epsilon=1, 0.1, 0.01$. The results can be seen in Table \ref{tab:conv_z_eps}, as expected the variables $(E_r\,, T)$ converges with order $2$ for all regimes of $\epsilon$, while the observed order for the conditional distribution $\rho$ depends on $\epsilon$: about $2$ for $\epsilon=1$, decreasing from about $1.5$ to $1.2$ for $\epsilon=0.1$, and between $1.9$ and $1.7$ for $\epsilon=0.01$ (Table~\ref{tab:conv_z_eps}). 

\begin{table}[t!]
  \centering
  \caption{Periodic problem with $\sigma=1$ convergence study in physical space $z$, $\sigma=1$, $2N_{\mu}=10$ (fixed), $\Delta t=0.1\,\Delta z^2$, $t=0.1$; reference solution with $N_z=1280$. }
  \begin{tabular}{cccccccc}
    \hline
    &$N_z$ & $L^2$ error $E_r$ & order & $L^2$ error $T$ & order & $L^2$ error $\rho$ & order \\
    \hline
    &20 & 1.87e-04 & --- & 1.86e-05 & --- & 1.36e-04 & --- \\
    $\epsilon=1$&40 & 4.80e-05 & 1.96 & 4.61e-06 & 2.01 & 3.35e-05 & 2.02 \\
    &80 & 1.21e-05 & 1.99 & 1.15e-06 & 2.00 & 7.99e-06 & 2.07 \\
    &160 & 3.00e-06 & 2.01 & 2.84e-07 & 2.02 & 1.81e-06 & 2.14 \\
    \hline
    &20 & 8.55e-04 & --- & 1.63e-04 & --- & 8.46e-05 & --- \\
    $\epsilon=0.1$&40 & 2.17e-04 & 1.98 & 4.12e-05 & 1.98 & 2.92e-05 & 1.53 \\
    &80 & 5.41e-05 & 2.00 & 1.03e-05 & 2.01 & 1.18e-05 & 1.30 \\
    &160 & 1.32e-05 & 2.03 & 2.51e-06 & 2.03 & 5.04e-06 & 1.23 \\
    \hline
    &20 & 9.25e-04 & --- & 1.80e-04 & --- & 4.47e-07 & --- \\
    $\epsilon=0.01$&40 & 2.35e-04 & 1.98 & 4.55e-05 & 1.98 & 1.20e-07 & 1.90 \\
    &80 & 5.87e-05 & 2.00 & 1.14e-05 & 2.00 & 3.33e-08 & 1.84 \\
    &160 & 1.45e-05 & 2.02 & 2.82e-06 & 2.02 & 9.99e-09 & 1.74 \\
    \hline
  \end{tabular}
  \label{tab:conv_z_eps}
\end{table}

%------------------------------------------------
\subsection{Free-streaming test with Marshak wave condition}\label{sec:free_stream_MW}
From here on out we will test our formulation and solver with \emph{Marshak-Wave initial data and boundary conditions}:  We will be solving in physical space $z\in[0,1]$. The initial state is $T=T_0=1.6667\times10^{-4}$, $E_r=T_0^4$, $F=0$ and $\rho=1/2$.  The inflow is isotropic, $I(0,\mu)=T_L^4/2$ for $\mu>0$ with $T_L=1$, and $I(1,\mu)=T_0^4/2$ for $\mu<0$. For our conditional system we used the boundary conditions defined as in Section \ref{sec:MW_BC}. For this test we are going to test the free-streaming setup ($\sigma=0$ and $\epsilon=1$).

For this problem we can write and exact solution for $I$.

\begin{equation}
    I(z,\mu,t)=\begin{cases}
        \frac{T_L^4}{2}&\text{ if } \mu>0 \text{ and } z-\mu t<0,\\
        \frac{T_0^4}{2}&\text{ otherwise.}
    \end{cases}
\end{equation}

And its first two moments can be computed exactly

\begin{equation}
    E_r(z,t)=\begin{cases}
        T_0^4+\frac{[T_L^4-T_0^4]}{2t}(t-z)
        &\text{ if } 0\leq z\leq t \\
        T_0^4&\text{ if }z>t
    \end{cases}\label{eq:fs_Er_MW}
\end{equation}

and 

\begin{equation}
    F(z,t)=\begin{cases}
        \frac{[T_L^4-T_0^4]}{4}\left(1-\frac{z^2}{t^2}\right)
        &\text{ if } 0\leq z\leq t \\
        0 &\text{ if }z>t
    \end{cases}\label{eq:fs_F_MW}
\end{equation}

\begin{figure}[t!]
\begin{minipage}[b]{0.49\linewidth}
    \centering
     \includegraphics[width=\linewidth]{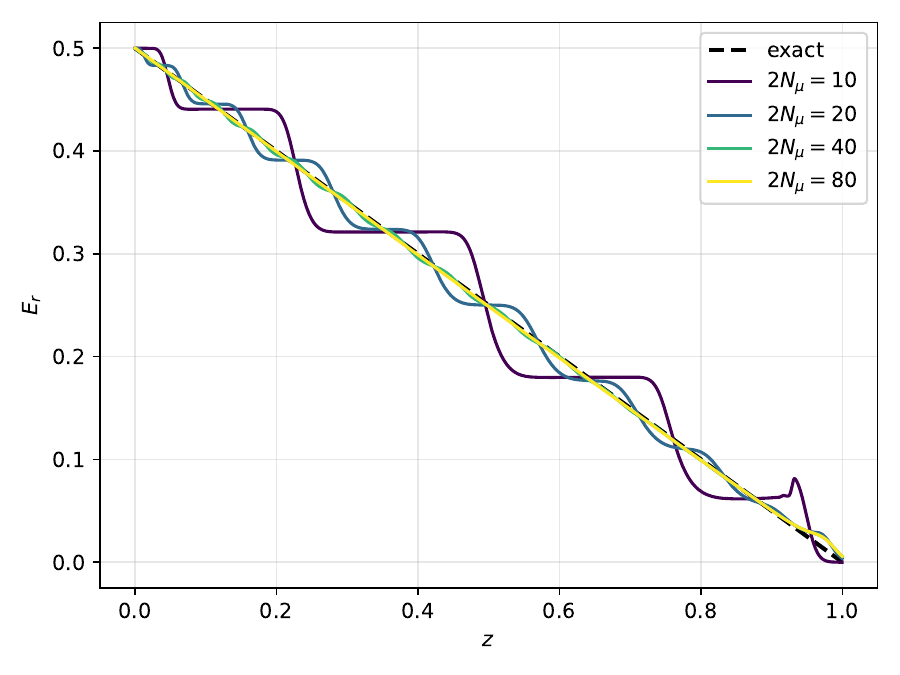}
    \caption{Free-streaming Marshak wave test. $E_r$ as $N_{\mu}$ increases, the numerical solution converges to the exact $E_r$ (See \eqref{eq:fs_Er_MW}). $N_z=1000$, $\Delta t= 0.1\cdot\Delta z$}
    \label{fig:fs_conv_Er}
\end{minipage}%
\hfill
\begin{minipage}[b]{0.49\linewidth}
    \centering
       \includegraphics[width=\linewidth]{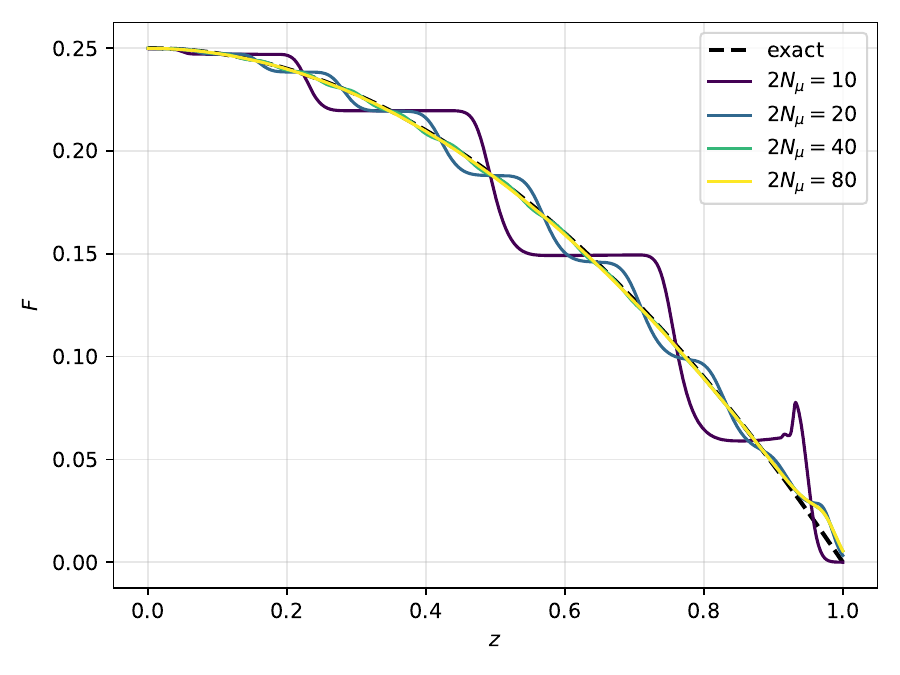}
        \caption{Free-streaming Marshak wave test. $F$ as $N_{\mu}$ increases, the numerical solution converges to the exact $F$ (See \eqref{eq:fs_F_MW}). $N_z=1000$, $\Delta t= 0.1\cdot\Delta z$}
        \label{fig:fs_conv_F}
\end{minipage}
\end{figure}

The idea of this test is to verify that out boundary conditions set-up is consistent (See Section\ref{sec:MW_BC}). Now we can use the exact solutions, if we are correct, then as $N_{\mu}$ increases we will see that our numerical $E_r$ and $F$ converge to the continuous line for $E_r$ and parabola for  $F$. For this experiment we let $N_z=1000$ fixed and $\Delta t=0.1\cdot\Delta z$. We evolve the equations up to final time $t_{final}=1$, this is when the solution touches the right boundary.  As we can see in Figures \ref{fig:fs_conv_Er} and \ref{fig:fs_conv_F}, we see that as $N_{\mu}$ increases the solution converges to the correct limit, and the boundaries are correct. 

%-------------------------------------------------
\subsection{Marshak wave test}\label{sec:mw_test}

%We consider the following nondimensional Marshak wave problem on $z\in[0,1]$ with $\sigma:=\sigma(T)=T^{-3}$, $C_v=100$. The initial state is $T=T_0=1.6667\times10^{-4}$, $E_r=T_0^4$, $F=0$ and $\rho=1/2$. The inflow is isotropic, $I(0,\mu)=T_L^4/2$ for $\mu>0$ with $T_L=1$, and $I(1,\mu)=T_0^4/2$ for $\mu<0$. For our conditional system we used the boundary conditions defined as in Section \ref{sec:MW_BC}. For all our runs, we fix $N_z=100$, $2N_{\mu}=10$ For all our experiments we take $\Delta t=\Delta z^2$.

We consider the following nondimensional Marshak wave problem on $z\in[0,1]$ with $\sigma:=\sigma(T)=T^{-3}$, $C_v=100$. The initial state and boundary conditions are the same as in the previous subsection. For all our runs, we fix $N_z=100$, $2N_{\mu}=10$ For all our experiments we take $\Delta t=\Delta z^2$.

\begin{figure}
    \centering
        \caption{Marshak wave: material temperature $T$ at $t_{final}=10$ computed from the conditional scheme for $\epsilon=1,\,0.1,\,10^{-3}$, compared with the nonlinear diffusion solution $T_{\mathrm{diff}}$. As $\epsilon\to0$ the conditional solution converges to the diffusion solution. $N_z=100$, $2N_{\mu}=10$.} 
    \includegraphics[width=0.5\linewidth]{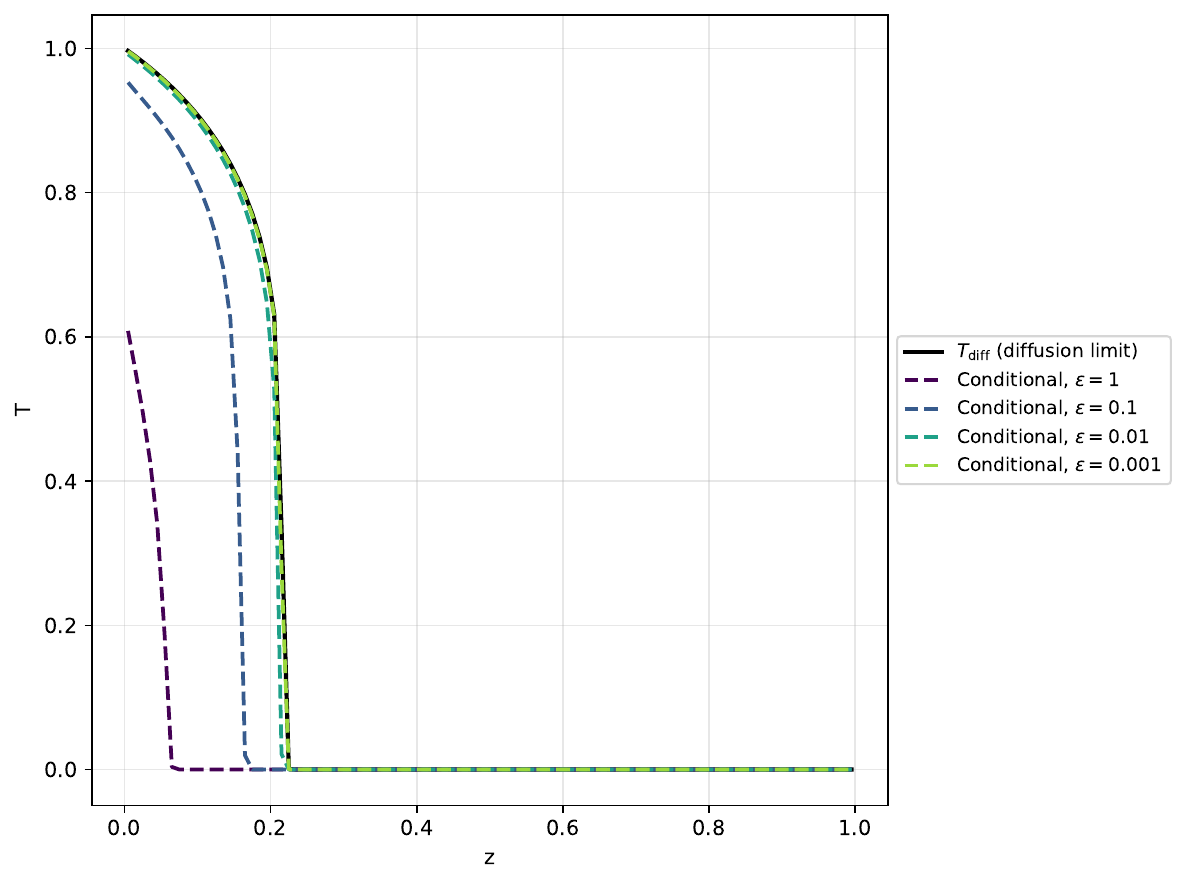}

    \label{fig:ap_mw}
\end{figure}

Our first test is to test the AP property i.e. Theorem \ref{thm:ap_diff}   in the context of the Marshak wave test. To do so we compute the solution for different values of $\epsilon$ up to $t_{final}=10$ and compare to $T_{\mathrm{diff}}$ obtain from solving Equation \eqref{eq:limit_scheme_diff} with the Dirichlet boundary conditions $T(0,t)=T_L$ and $T(1,t)=T_0$, where $T_0$ is the previous prescribed initial condition. Figure \ref{fig:ap_mw} shows that effectively as $\epsilon$ decreases we convergence to the diffusion solution. 

\begin{figure}[t!]
\begin{minipage}[b]{0.47\linewidth}
    \centering
    \includegraphics[width=\linewidth]{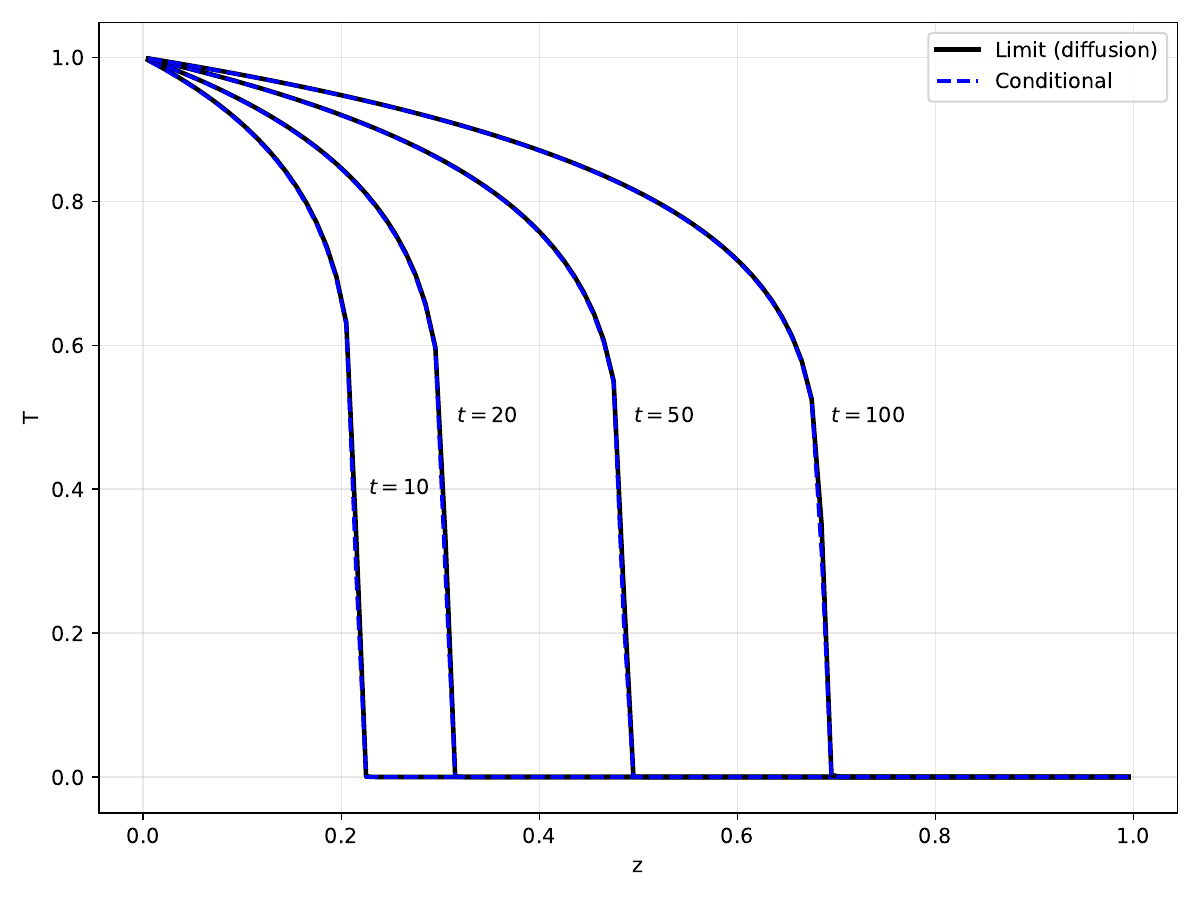}
    \caption{Marshak wave profile with $\epsilon=10^{-3}$, $N_z=100$, $2N_{\mu}=10$, final time $t_{final}=100$. Conditional solution blue dashed and diffusion limit black solid.}
    \label{fig:mw_time}
\end{minipage}%
\hfill
\begin{minipage}[b]{0.47\linewidth}
    \centering
    \includegraphics[width=\linewidth]{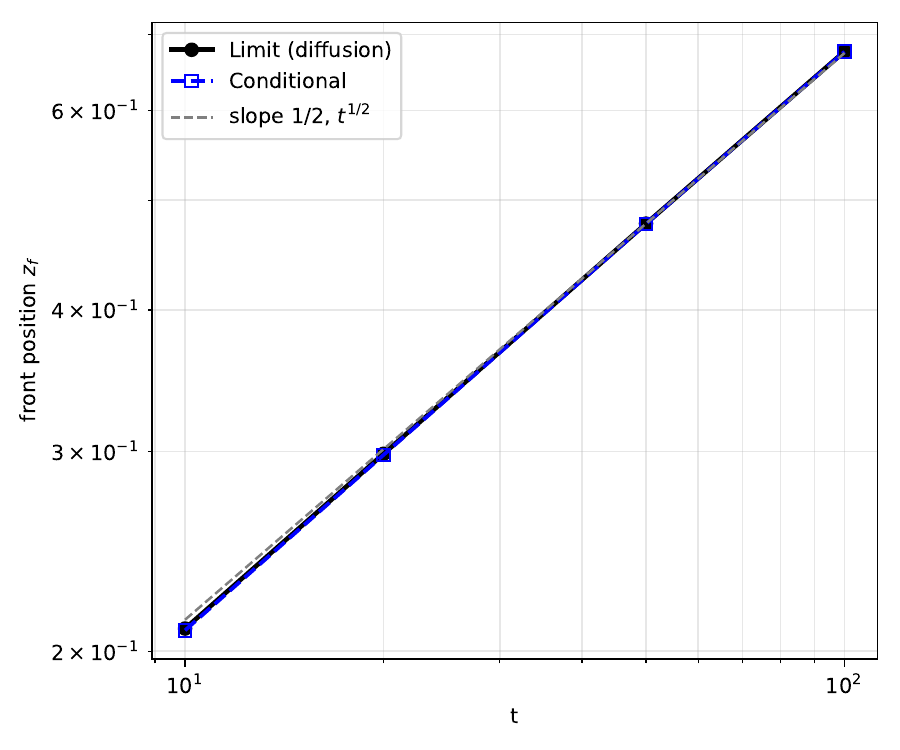}
    \caption{Front evolution for different times $t$. $\epsilon=10^{-3}$, $N_z=100$, $2N_{\mu}=10$, for the conditional and diffusion limit.}
    \label{fig:front_evolution_mw}
\end{minipage}
\end{figure}

With the same parameters we fix $\epsilon=10^{-3}$ and compare our solution with the limit solution at different times $t=10$, $20$, $50$ and $100$. ( See Figure~\ref{fig:mw_time}). Our scheme remains consistent with the diffusion limit as the wave propagates. In Figure \ref{fig:front_evolution_mw} we see the evolution of the front positions for both the conditional formulation and diffusion limit  we can see that front positions scale as $t^{1/2}$, consistent with self-similar nonlinear diffusion.

\begin{figure}
\centering
    \includegraphics[width=0.5\linewidth]{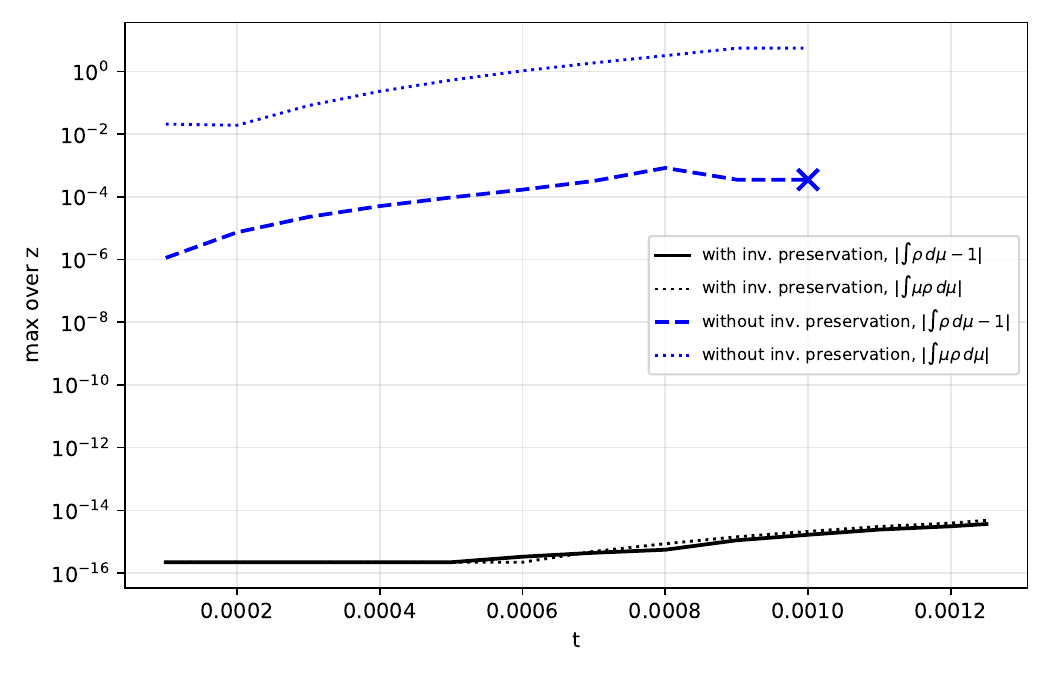}
    \caption{Error of the invariants for the Marshak wave test.  $\epsilon=10^{-3}$, $N_z=100$, $2N_{\mu}=10$, final time $t_{final}=0.00125$. ``$\times$'' denotes the point in time where the simulation without invariants stops converging. We compare with and without enforcing invariance preservation.}
    \label{fig:invariance_drift}
\end{figure}

\begin{figure}[t!]
\centering
\begin{minipage}[t]{0.49\linewidth}
    \centering
    \includegraphics[width=\linewidth]{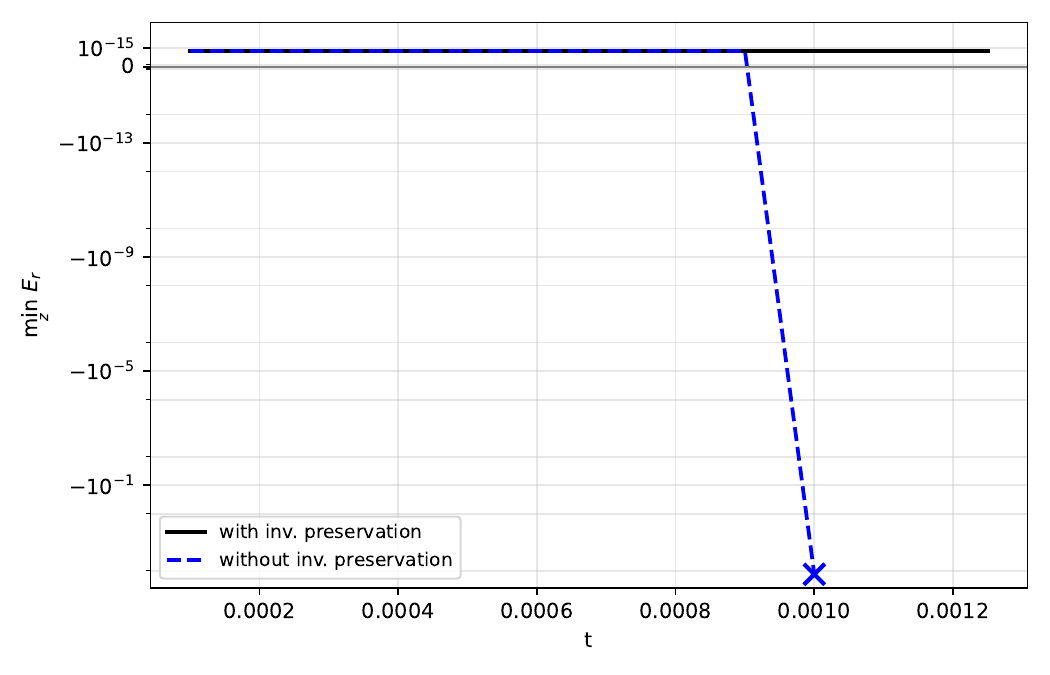}
    \caption{ $\min_{z} E_r$ comparison at each time step.  Marshak wave profile with $\epsilon=10^{-3}$, $N_z=100$, $2N_{\mu}=10$, final time $t_{final}=0.00125$. Conditional solution blue dashed and diffusion limit black solid.``$\times$'' denotes the point in time where the simulation without invariants stops converging. We compare with and without enforcing invariance preservation}
    \label{fig:inv_positivity_Er}
\end{minipage}%
\hfill
\begin{minipage}[t]{0.49\linewidth}
    \centering
    \includegraphics[width=\linewidth]{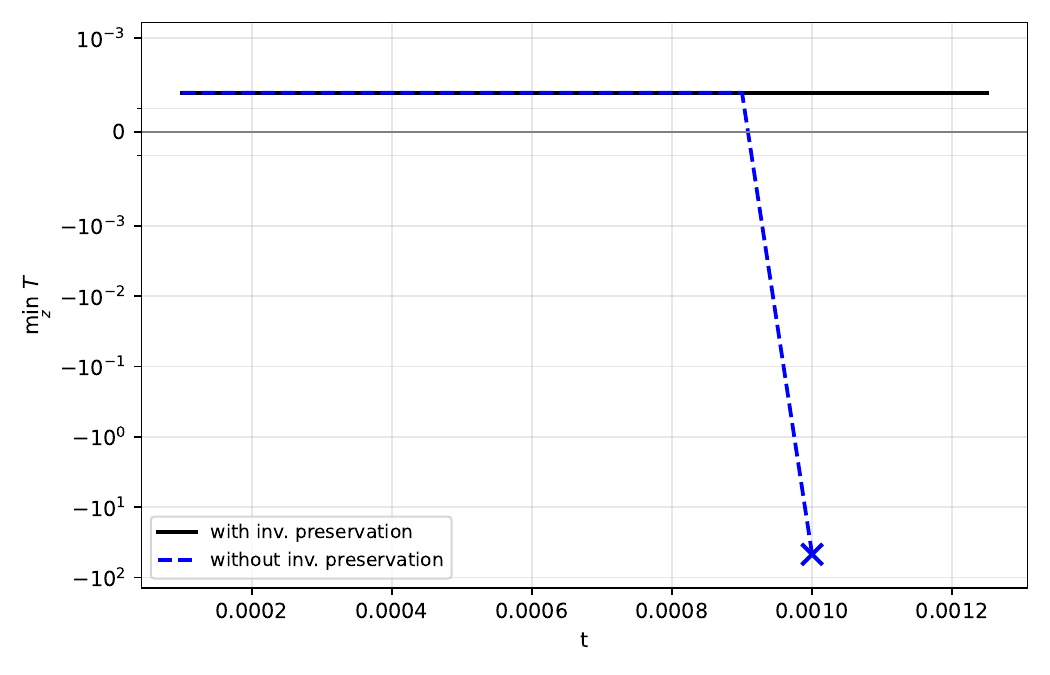}
    \caption{ $\min_{z} T$ comparison at each time step.  Marshak wave profile with $\epsilon=10^{-3}$, $N_z=100$, $2N_{\mu}=10$, final time $t_{final}=0.00125$. Conditional solution blue dashed and diffusion limit black solid.``$\times$'' denotes the point in time where the simulation without invariants stops converging. We compare with and without enforcing invariance preservation}
    \label{fig:inv_positivity_T}
\end{minipage}
\end{figure}

Something we have not discussed is the importance of preserving invariants \eqref{eq:invariant_preservation_constrain}. Here we will fix $\epsilon=10^{-3}$, $N_z=100$, $2N_{\mu}=10$ and evolve the equation up to final time $t_{final}= 1.25\times 10^{-3}$. We will compare the simulation with and without invariance preservation. We will stop the simulation if we do not obtain convergence, the code will stop if we either reach more than $200$ iterations for the outer loop or $500$ iterations for the inner loop (the moment-temperature system). We can see the results in Figures \ref{fig:invariance_drift}-\ref{fig:inv_positivity_Er}, the ``$\times$'' denotes the time where the simulation stops. First we can notice that without invariance the simulation only reaches around $t=0.001$ before stopping, this happens because the inner moment-temperature system goes over the cap of $500$ iterations. From Figure \ref{fig:invariance_drift} we can see that the invariants in $\rho$ have to be enforced otherwise the equation itself is not going to preserve it. Now we can see from Figures \ref{fig:inv_positivity_Er} and \ref{fig:inv_positivity_T} that right before we reached the stopping time of the non-invariant enforced simulation, we get negative nonphysical values for $E_r$ and $T$, this stresses the importance of preserving invariants not only because of convergence but also to keep the physics correctly throughout the simulation. 

\begin{remark}
Let $\delta_0=\langle1,\rho\rangle_\mu-1$ and $\delta_1=\langle\mu,\rho\rangle_\mu$, without the constrain \eqref{eq:invariant_preservation_constrain}, the moments of $\rho$ are $1+\delta_0$ and $\delta_1$ instead of $1$ and $0$.
The intensity reconstructed from $\rho$ then has the moments
\begin{equation}
    \langle1,I\rangle_\mu=E_r\,(1+\delta_0),\qquad \langle\mu,I\rangle_\mu=F+E_r\,\delta_1,
\end{equation}
instead of $E_r$ and $F$. In particular, the Eddington factor that closes the moment system,
$\eddington=\langle\mu^2,\rho\rangle_\mu$, is no longer the Eddington factor of the intensity it represents:
since $\langle\mu^2,I\rangle_\mu=E_r\langle\mu^2,\rho\rangle_\mu$,
\begin{equation}
    \frac{\langle\mu^2,I\rangle_\mu}{\langle1,I\rangle_\mu}=\frac{\eddington}{1+\delta_0}\neq\eddington
    \quad\text{when }\delta_0\neq0 .
\end{equation}
The closure fed to the moment system is then inconsistent with $E_r$ and $F$. This inconsistency grows with
the drift; in the Marshak test without the projection it eventually prevents the outer iteration from
converging and produces negative $E_r$ and $T$.
\end{remark}

\begin{figure}
    \centering
    \includegraphics[width=0.5\linewidth]{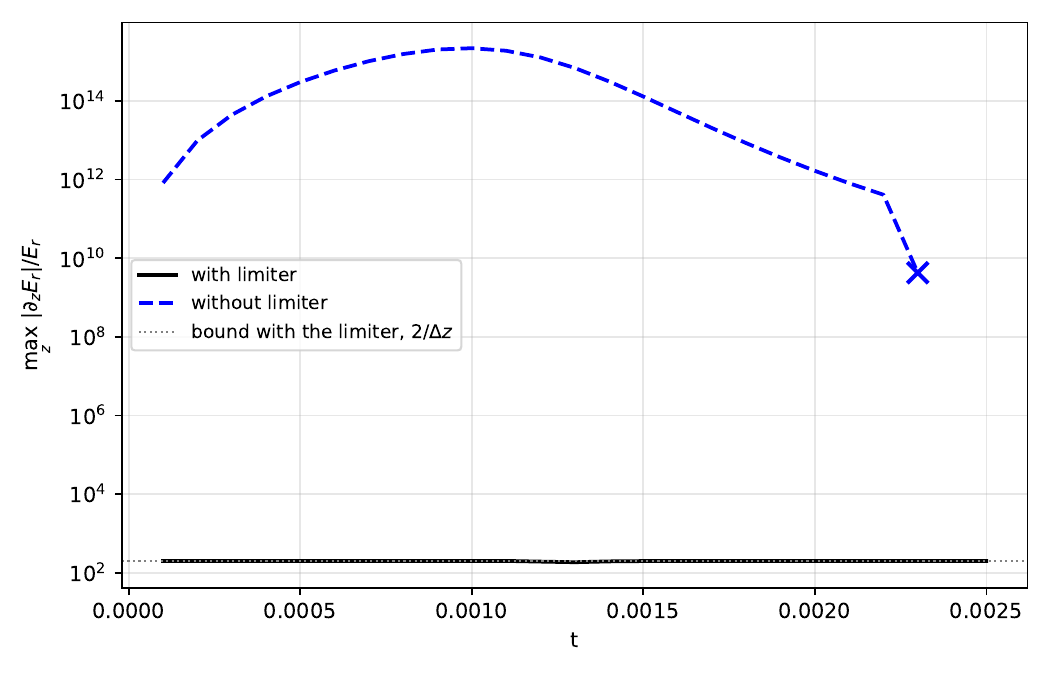}
    \caption{Comparison of $\max_z \left|E_r^{-1}\partial E_r/\partial z\right|$ with and without limiting procedure. $\epsilon=10^{-3}$, $N_z=100$, $2N_{\mu}=10$, final time $t_{final}=2.5\times 10^{-3}$. ``$\times$'' denotes the point in time where the simulation without invariants stops converging. }
    \label{fig:limiter_quotient}
\end{figure}

\begin{figure}[t!]
\centering
\begin{minipage}[t]{0.49\linewidth}
    \centering
    \includegraphics[width=\linewidth]{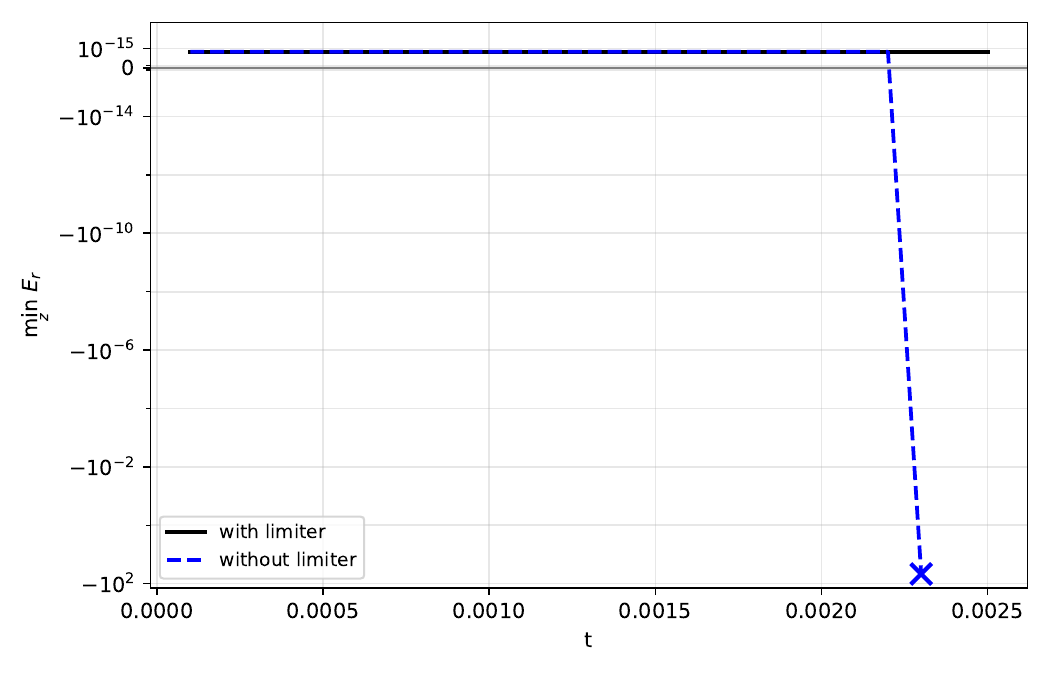}
    \caption{ $\min_{z} E_r$ comparison at each time step.  Marshak wave profile with $\epsilon=10^{-3}$, $N_z=100$, $2N_{\mu}=10$, final time $t_{final}=2.5\times 10^{-3}$. Conditional solution blue dashed and diffusion limit black solid.``$\times$'' denotes the point in time where the simulation without invariants stops converging. We compare with and without enforcing invariance preservation.} 
    \label{fig:lim_positivity_Er}
\end{minipage}%
\hfill
\begin{minipage}[t]{0.49\linewidth}
    \centering
    \includegraphics[width=\linewidth]{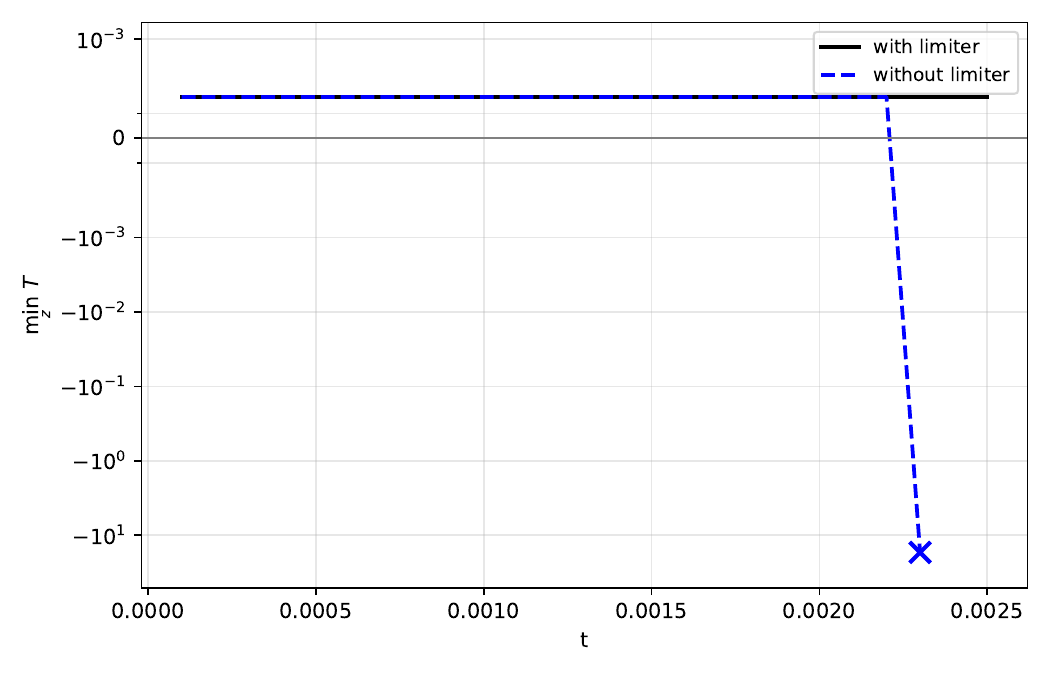}
    \caption{ $\min_{z} T$ comparison at each time step.  Marshak wave profile with $\epsilon=10^{-3}$, $N_z=100$, $2N_{\mu}=10$, final time $t_{final}=2.5\times 10^{-3}$. Conditional solution blue dashed and diffusion limit black solid.``$\times$'' denotes the point in time where the simulation without invariants stops converging. We compare with and without enforcing invariance preservation.}
    \label{fig:lim_positivity_T}
\end{minipage}
\end{figure}

Last but not least we also need to study the importance of the limiting procedure on $\partial_zE_r$ in Section \ref{sec:limiter}, under the same parameters and caps for determining convergence this time $t_{final}=2.5\times 10^{-3}$. Just as in the invariant preservation case our simulation stops since the moment-temperature system did not converge after $500$ iterations. In Figure \ref{fig:limiter_quotient} we compare the ratio $\max_z \left| E_r^{-1}\partial E_r/\partial z \right|$ with and without the limiting procedure, we can see that right before the simulation is stopped, this value blows up, we can also see that the limiter bound \eqref{eq:limiter_bound} is effectively preserved. Now we can see from Figures \ref{fig:lim_positivity_Er} and \ref{fig:lim_positivity_T} that right before we reached the stopping time of the non-limited simulation, we get negative nonphysical values for $E_r$ and $T$, this underscores the importance of the limiting procedure in our solver. 
%--------------------------------------------------------------------------
\subsection{Optically thin--thick material interface} \label{sec:multimaterial}
This test checks that the formulation and the numerical method can handle, in a single run, an optically thin region in which the radiation nearly free-streams, followed by an abrupt transition to an optically thick region. For this problem we are going to use the same data as the Marshak wave test (Section~\ref{sec:mw_test}), except for the cross-section $\sigma:=\sigma(z,T)$, which now also depends on the physical space $z$ in the following way,

\begin{equation}
    \sigma(z,T)=\frac{\kappa(z)}{T^3}
\end{equation}

where
\begin{equation}
    \kappa(z)=\begin{cases}
        10^{-9}&\text{ if }0\leq z\leq 0.1,\\
        1      &\text{otherwise.}
    \end{cases}
\end{equation}

The factor $\kappa$ jumps by nine orders of magnitude across the interface at $z=0.1$, so at the same temperature the opacity of the layer $0\leq z\leq0.1$ is $10^{-9}$ times that of the material to its right. To the right of the interface the opacity $\sigma=T^{-3}$ is of order one behind the front, and very large ahead of it, in the cold material ($\sigma(T_0)\approx2\times10^{11}$). We are also setting up $\epsilon=1$, so the optical thickness of the right region comes from $\sigma$ and not from a small $\epsilon$. We take $\Delta t = 0.1\Delta z$ and $\theta=1$ for our limiting procedure, otherwise the simulation fails (the minmod limiter of Section~\ref{sec:limiter}).

The two regions use different parts of the method. In the thin layer the absorption and emission terms in the update \eqref{eq:rho_update} are negligible, so $\rho$ is advanced essentially by the semi-Lagrangian streaming step. The Eddington factor $\eddington=\langle\mu^2,\rho\rangle$ is then computed from this transported, generally anisotropic $\rho$; it is not set to $1/3$. In the thick region the absorption--emission terms dominate the same update and, as in the proof of Theorem~\ref{thm:AP_rho_edd}, drive $\rho$ toward $1/2$ and $\eddington$ toward $1/3$, so the moment system there behaves like the diffusion limit.

\begin{figure}
    \centering
    \includegraphics[width=0.5\linewidth]{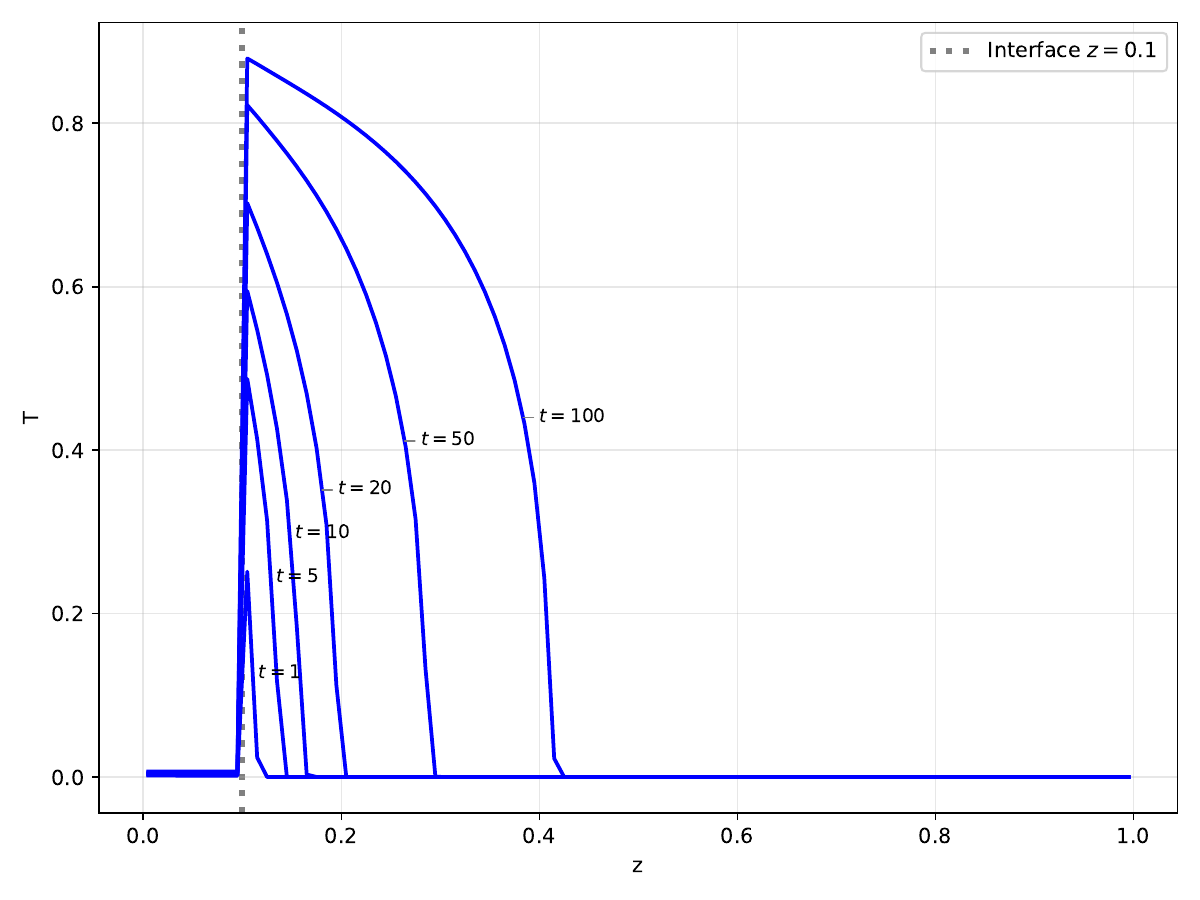}
    \caption{Multimaterial wave profile: material temperature $T$ at $t=1,5,10,20,50,100$. The dotted line is the interface at $z=0.1$. $\theta=10^{-9}$ ($\sigma=10^{-9}T^{-3}$) on the left and $\theta=1$ ($\sigma=T^{-3}$) at the right of the interface, $\epsilon=1$. $N_z=100$, $2N_{\mu}=10$, final time $t_{final}=100$.}
    \label{fig:interface_evol}
\end{figure}

In Figure \ref{fig:interface_evol} we can see the evolution: before the interface we have transport, and then the radiation wave starts to appear as time goes on. The thin layer absorbs very little, so the material there stays close to its initial temperature on the scale of the figure, and the radiation reaches the interface nearly unattenuated. It is deposited in the first cells of the thick material, where $T$ rises from the cold state to its peak within few cells of the interface. From there a Marshak wave propagates into the thick material. The temperature just behind the interface is not fixed: it increases as the thick material heats, from about $0.25$ at $t=1$ to about $0.9$ at $t=100$, as expected for a wave driven by an incident radiation flux. By $t=100$ the front has reached $z\approx0.4$. The profiles stay sharp at the front and monotone behind it, and no oscillations or negative temperatures are visible, either at the interface or at the front, underpinning the robustness of the numerical strategy for the new formulation.

\subsection{Su-Olson \cite{SU19971035}} \label{sec:su_olson} For the Su-Olson 
problem, we consider that our original problem has a constant cross-section $\sigma$ an isotropic source $S/2$, i.e
\begin{equation}
\frac{\partial I}{\partial t}+\mu\frac{\partial I}{\partial z}=\sigma\left(\frac{T^4}{2}-I\right)+\frac{ S}{2},
\end{equation}
and for the material temperature equation we are going to assume, $C_v=4T^3$, which transform the material-temperature equation in
\begin{equation}
    \frac{\partial (T^4)}{\partial t}=\sigma(E_r-T^4),
\end{equation}
Thus if we set $V=T^4$ we linearize the coupled system into

\begin{align}
   \quad \frac{\partial I}{\partial t} + \mu\frac{\partial I}{\partial z}=\sigma\left(\frac{V}{2} - I \right)+\frac{S}{2},    \label{eq:normalized_1d_rad_trans_so}
\\
\frac{\partial V}{\partial t} = \sigma\left(E_r - V\right), \label{eq:scaled_mat_ener_su_olson}
\end{align}

And the conditional equation linearized in temperature would be, 
\begin{align}
    \frac{\partial \rho}{\partial t} +\mu \frac{\partial \rho}{\partial z} &=
    E_r^{-1}\Big[(\sigma V +S)\left(\frac{1}{2}-\rho\right) +\rho \left(\frac{\partial F}{\partial z} -\mu
    \frac{\partial E_r}{\partial z}  \right) \nonumber\\
    &\qquad\qquad +\frac{3}{2}\mu \left(\frac{\partial}{\partial z}
    \left(\eddington E_r \right)-\mu \frac{\partial F}{\partial z} \right)\Big],\label{eq:so_cond_rad_transport_eqn}  \\
    %%%
    \frac{\partial E_r}{\partial t} + \frac{\partial F}{\partial z} &= \sigma \left( V - E_r \right)+S, \label{eq:so_rad_ener_eqn} \\
    %%%
    \frac{\partial F}{\partial t} +\frac{\partial}{\partial z}\left(\eddington E_r \right) &= -\sigma F,\label{eq:so_rad_flux_eqn} \\
    %%%
   \frac{\partial V}{\partial t} &= \sigma\left(E_r - V\right),\label{eq:so_mat_ener_eqn}
\end{align}

In contrast to the original paper, only the moment-temperature system gets linearized, since for the conditional formulation solve, we still need a nonlinear solve. The source $S$ 

\begin{equation}
S(z,t)=\frac{1}{2z_0}\,\Theta(z_0-|z|)\,\Theta(t_0-t)
\end{equation}

with $z_0=0.5$, and $t_0=10$, And $\Theta$ is the Heaveside step function. We are going to ve solving this in the interval $[0,L_z]$, and have reflecting boundary conditions on the left limit $z_L=0$ and right limits $z_R=L_z$. See Section \ref{sec:refl_bc} for the discussion. Since the simulation is never going to touch the far right limit, we will use the same Marshak wave boundary conditions with initial temperature $V_0=T_0^4=10^{-10}$.  Our initial data is $\rho(z,\mu,0)=1/2$, $E_r(z,0)=V(z,0)=T_0^4$ and $F=0$. 

\begin{figure}[t!]
    \centering
    \begin{subfigure}[b]{0.49\linewidth}
        \centering
        \includegraphics[width=\linewidth]{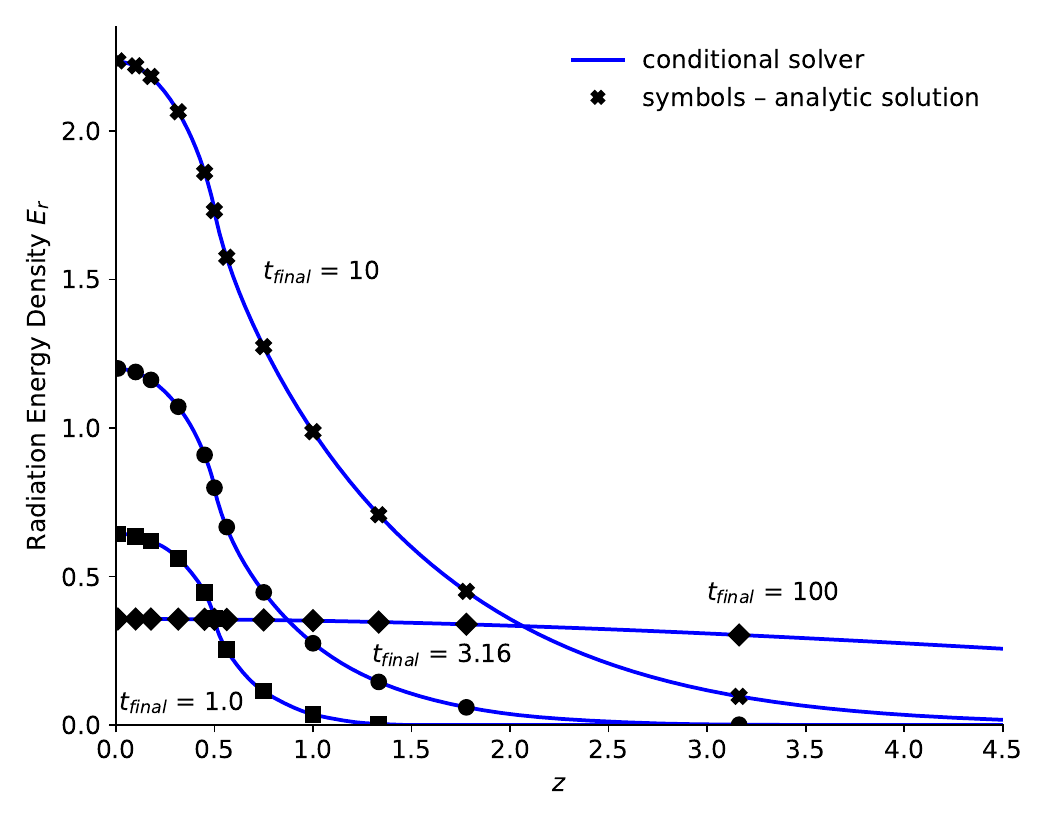}
        \caption{Radiation energy density $E_r$}
        \label{fig:rad_energy_su_olson}
    \end{subfigure}\hfill
    \begin{subfigure}[b]{0.49\linewidth}
        \centering
        \includegraphics[width=\linewidth]{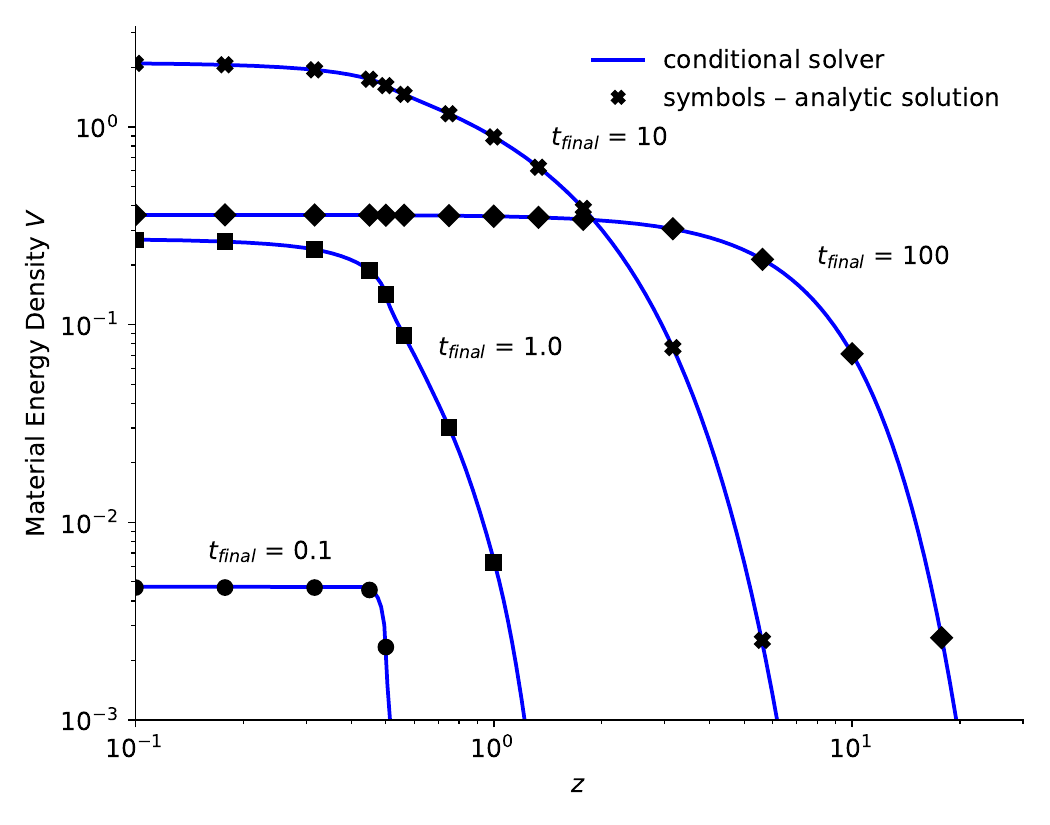}
        \caption{Material energy density $V$}
        \label{fig:mat_energy_su_olson}
    \end{subfigure}
    \caption{Su--Olson benchmark: conditional solver (lines) versus the
             transport solution of Su \& Olson (symbols).}
    \label{fig:su_olson}
\end{figure}

For this simulation we set $z_0=0.5$, $2N_{\mu}=10$, and $\sigma=1$, in the following we reproduce the results of \cite{SU19971035} (See Figures 1 and 2 in that paper) , we take a large $L_z$,  for $t_{final}=0.1, 1.0, 3.16, 10.0$ we take physical domain $[0,12]$, $\Delta t = 0.001 $and $N_z=1200$, and for $t_{final}=100$, we use $N_z=2400$ with $\Delta t= 0.01$, and physical domain $[0,120]$. In Figures \ref{fig:rad_energy_su_olson} and \ref{fig:mat_energy_su_olson} 
we compare our results with the obtained in \cite{SU19971035} we obtain the same reuslts that they do.

%% file: Sections/sec_conclusion.tex
\section{Conclusion}
\label{sec:conclusion}
We presented a conditional formulation of one-dimensional gray thermal radiative transfer in which the radiation intensity is expressed through a conditional radiation intensity $\rho$ whose zeroth and first angular moments are fixed. The radiation energy density and flux are then evolved only by the moment equations, which carry the diffusion asymptotics and the material--radiation energy exchange, while the kinetic equation for $\rho$ reduces to streaming and a local relaxation toward isotropy. We discretized $\rho$ with a semi-Lagrangian method, enforced the moment constraints with an $L^2$ projection and a limiting procedure in one of the source terms, and solved the moment--temperature system with a staggered finite-difference scheme and a Newton iteration with nonlinear elimination of the temperature. The resulting scheme conserves total energy discretely and is asymptotic preserving: as $\epsilon\to0$ it reduces to a consistent discretization of the nonlinear diffusion equation. Numerical tests confirmed second-order spatial convergence for smooth free streaming, convergence of the Eddington factor to $1/3$ and of the temperature to the diffusion solution in the AP test, and agreement with the diffusion solution for an optically thick Marshak wave, we also tested and interface problem and the Su-Olson test. Future work includes reformulation of the multigroup equation, also higher dimensions, positivity of the reconstructed intensity $I$, and the application of modern tensor techniques.

\subsection{Data availability}
\label{sec:data_avai}
The source code generated and analyzed in the current study is available at
\url{https://github.com/afgalindo/Conditional-Radiation}.

\subsection{Competing interests}
The authors declare that they have no competing interests.

%% file: Sections/sec_acknowledgments.tex
\section*{Acknowledgments}

AGO gratefully acknowledges support from the Oden Institute for Computational Engineering and Sciences. AGO also acknowledges a one-month research stay at the Hausdorff Center for Mathematics in Bonn, funded by the Deutsche Forschungsgemeinschaft (DFG, German Research Foundation) under Germany's Excellence Strategy -- EXC-2047/2 -- 390685813. AGO and WTT acknowledge support from the National Science Foundation (NSF) under Grant No.~DMS-1929284 for a research stay at the Institute for Computational and Experimental Research in Mathematics (ICERM) in Providence, RI, during the \emph{Empowering a Diverse Computational Mathematics Research Community} program, where preliminary discussions of this work took place. WTT was partially supported by the U.S. Department of Energy (DOE) Office of Science, Advanced Scientific Computing Research (ASCR), through the Mathematical Multifaceted Integrated Capability Centers (MMICCs) program from 2024 to 2025, and through the ASCR Early Career Research Program from 2025 to 2026. BSS was supported by the DOE Office of Advanced Scientific Computing Research Applied Mathematics program through Contract No. 89233218CNA000001. This work was performed under the auspices of the National Nuclear Security Administration of the U.S. Department of Energy at Los Alamos National Laboratory, managed by Triad National Security, LLC, under Contract No.~89233218CNA000001.

%% file: Sections/appendix.tex
\appendix
% \section{Derivation of the conditional transport equation}
% \label{sec:appendix_derivation}

% \AGO{I honestly think the derivation we did above is good enough..}
\section{Matrices for the moment--temperature solve: Periodic case}
\label{sec:appendix_matrices_nls_mt}
This appendix gives the matrices of Section~\ref{sec:nl_solve_mt}. Let $\mathbf{E}=(E_{r,1},\dots,E_{r,N_z})$, $\mathbf{F}=(F_{1/2},\dots,F_{N_z+1/2})$ and $\mathbf{T}=(T_1,\dots,T_{N_z})$. 

\begin{itemize}
    \item $\mathbf{M}_E$ is the $N_z\times N_z$ diagonal mass matrix with diagonal entries $(\mathbf{M}_E)_{jj}=\sigma_{E,j}=1/\Delta t+\sigma(T_j)/\epsilon^2$.
    \item $\mathbf{D}_E$ is the scaled finite-difference matrix for the fluxes, of size $N_z\times (N_z+1)$: $\mathbf{D}_E=\tilde{\mathbf{D}}\,(\epsilon\Delta z)^{-1}$, where $\tilde{\mathbf{D}}$ has main diagonal $-1$ and first superdiagonal $+1$, so that $(\mathbf{D}_E\mathbf{F})_j=(F_{j+1/2}-F_{j-1/2})/(\epsilon\Delta z)$.
    \begin{equation}
    \mathbf{D}_E=(\epsilon\Delta z)^{-1}\begin{bmatrix}
        -1&1&\cdots&0&\cdots\\
        0 & -1&1&\cdots& 0\\
        \vdots&\ddots
    \end{bmatrix}
    \end{equation}
    \item $\mathbf{B}$ is the diagonal nonlinear operator $\mathbf{B}(\mathbf{T})_j=\sigma_jT_j^4/\epsilon^2$ (Section~\ref{sec:nl_solve_mt}); in the Newton iteration it is linearized at $\mathbf{T}_0$.
    \item The matrix $\mathbf{D}_F$ discretizes $\partial_z(\eddington\,\cdot)$ at the faces: row $j+1/2$ has $-\eddington_j/(\epsilon\Delta z)$ in column $j$ and $+\eddington_{j+1}/(\epsilon\Delta z)$ in column $j+1$. For periodic boundaries the faces $z_{1/2}$ and $z_{N_z+1/2}$ coincide, so $\mathbf{F}$ has $N_z$ independent entries, column indices are taken modulo $N_z$, and
    \begin{equation}
        \mathbf{D}_F(\eddington)=-\mathbf{D}_E^{T}\,\mathrm{diag}(\eddington),
    \end{equation}
    which is the identity used in Section~\ref{sec:nl_solve_mt}. In matrix form (rows $j+1/2=1/2,\dots,N_z-1/2$),
    \begin{equation}
    \mathbf{D}_F(\eddington)=(\epsilon\Delta z)^{-1}\begin{bmatrix}
        \eddington_1&0&\cdots&0&-\eddington_{N_z}\\
        -\eddington_1 & \eddington_2&\cdots&0& 0\\
        \vdots&\ddots&\ddots&&\vdots\\
        0&\cdots&0&-\eddington_{N_z-1}&\eddington_{N_z}
    \end{bmatrix},
    \end{equation}
    \item $\mathbf{M}_F$ is the diagonal mass matrix for $\mathbf{F}$, with diagonal entries $(\mathbf{M}_F)_{j+1/2}=\sigma_{F,j+1/2}=1/\Delta t+\tilde\sigma_{j+1/2}/\epsilon^2$.
    \item $\mathbf{M}_T$ is the $N_z\times N_z$ diagonal matrix with $(\mathbf{M}_T)_{jj}=\sigma(T_j)/\epsilon^2$.
    \item $\tilde{\mathbf{B}}$ is the diagonal nonlinear operator $\tilde{\mathbf{B}}(\mathbf{T})_j=C_vT_j/\Delta t+\sigma_jT_j^4/\epsilon^2$, of size $N_z\times N_z$.

    \item The right-hand sides are

    \begin{align*}
        \mathbf{s}_E=&\frac{1}{\Delta t}\mathbf{E}^{(n)}\\
        \mathbf{s}_F=&\frac{1}{\Delta t}\mathbf{F}^{(n)}\\
        \mathbf{s}_T=&\frac{C_v}{\Delta t}\mathbf{T}^{(n)}
    \end{align*}
\end{itemize}

\subsection{Marshak wave implementation details}
The Marshak wave problem requires the following changes. Together they impose the boundary fluxes as Dirichlet data, $F_{1/2}=F_L^{(s)}$ and $F_{N_z+1/2}=F_R^{(s)}$, lagged at the outer iterate $s$. Since $F_{L,R}^{(s)}$ depend on $E_r(z_L^+)$ and $E_r(z_R^-)$ from the previous outer iterate, the boundary coupling converges with the outer iteration.

\begin{itemize}
    \item $\mathbf{M}_F$ is of size $(N_z+1)\times(N_z+1)$, with interior diagonal entries $\sigma_{F,j+1/2}$ and first and last diagonal entries equal to $1$.
    \item $\mathbf{D}_F$ is computed differently, since we will send the boundary conditions to the source term (See next item). The new matrix looks 
    \begin{equation}
    \mathbf{D}_F(\eddington)=(\epsilon\Delta z)^{-1}\begin{bmatrix}
        0&0&\cdots&0\\
        -\eddington_1 & \eddington_2&\cdots& 0\\
        \vdots&\ddots&-\eddington_{N-1}&\eddington_N\\
        0&0&\cdots&0\\
    \end{bmatrix}
    \end{equation}
    \item The boundary conditions enter through the source term $\mathbf{s}_F$, which is unchanged except at the boundary faces:

    \begin{equation*}
        [\mathbf{s}_F]_{1/2}= F_L^{(s)}
    \end{equation*}
    \begin{equation*}
        [\mathbf{s}_F]_{N_z+1/2}= F_R^{(s)}.
    \end{equation*}
    and, for the interior faces,
      \begin{equation*}
        [\mathbf{s}_F]_{j+1/2}= \frac{1}{\Delta t}F^{(n)}_{j+1/2}.
    \end{equation*}
\end{itemize}

\section{Detailed algebraic derivation of the boundary moments} \label{sec:BC_derivation}
\subsection{Marshak wave}\label{app:mw_bc_derivation}
Here we work out explicitly the algebra leading to $E_L, F_L$ (left boundary) and $E_R, F_R$ (right boundary). We start with the left boundary condition. Given and incoming temperature $T_L$, we have the following inflow boundary condition for the intensity $I$,
\begin{equation}
    I(z_L,\mu) =
    \left\{
        \begin{array}{ccc}
            \dfrac{T_L^4}{2} &\text{if}  & \mu > 0\\
         I(z_L^+,\mu) & \text{if} & \mu < 0 
        \end{array}
    \right. 
\end{equation}

Notice that, 
\begin{equation}
    I(z_L^+,\mu) = E_r(z_L^+)\rho(z_L^+,\mu) + \frac{3}{2}\mu F_L,
\end{equation}
i.e., the outgoing intensity at the boundary is reconstructed from the interior values of $\rho$ and $E_r$, with the boundary flux $F_L$ in its $P_1$ component. We then observe that $E_L = E_L^- + E_L^+$, $F_L = F_L^- + F_L^+$, where these half moments are defined by
\begin{equation}
    E_L^- = \int_0^1 I(z_L,\mu)\,d\mu, \qquad E_L^+ = \int_{-1}^0 I(z_L^+,\mu)\,d\mu,
\end{equation}
\begin{equation}
    F_L^- = \int_0^1 \mu\, I(z_L,\mu)\,d\mu, \qquad F_L^+ = \int_{-1}^0 \mu\, I(z_L^+,\mu)\,d\mu.
\end{equation}
We know that $E_L^- = T_L^4/2$ and $F_L^- = T_L^4/4$. Then we need to determine $E_L^+$ and $F_L^+$. If we define $\mathbb{I}=\int_{-1}^{0}\rho(z^+_L,\mu)\,d\mu$ and $\mathbb{J}=\int_{-1}^{0}\mu\rho(z^+_L,\mu)\,d\mu$, then 
\begin{align*}
    E_L^+ &= E_r(z_L^+)\mathbb{I} + \frac{3}{2}\left(F_L^- + F_L^+\right)\int_{-1}^0 \mu\,d\mu\\
    &= E_r(z_L^+)\,\mathbb{I} + \frac{3}{2}\left(\frac{T_L^4}{4} + F_L^+\right)\left(-\frac{1}{2}\right)\\ 
    &= E_r(z_L^+)\,\mathbb{I} - \frac{3}{16}T_L^4 - \frac{3}{4}F_L^+.
\end{align*}
Next,
\begin{align*}
    F_L^+ &= \int_{-1}^0 \mu\, E_r(z_L^+)\rho(z_L^+,\mu)\,d\mu + \frac{3}{2}\left(\frac{T_L^4}{4}+F_L^+\right)\int_{-1}^0 \mu^2\,d\mu \\
    &=E_r(z_L^+)\,\mathbb{J} + \frac{T_L^4}{8} + \frac{F_L^+}{2},
\end{align*}
We can then easily see that
\begin{equation}
    F_L^+ = 2E_r(z_L^+)\,\mathbb{J} + \frac{T_L^4}{4}.
\end{equation}
So that
\begin{equation}
    F_L = 2E_r(z_L^+)\,\mathbb{J} + \frac{T_L^4}{2},
\end{equation}
therefore replacing in the formular we had found for $E^+_L$, 
\begin{align*}
    E_L &= \frac{T_L^4}{2} - \frac{3}{16}T_L^4 - \frac{3}{4}\left[2E_r(z_L^+)\,\mathbb{J} + \frac{T_L^4}{4}\right] + E_r(z_L^+)\,\mathbb{I}\\
    &=E_r(z_L^+)\left(\mathbb{I} - \frac{3}{2}\mathbb{J}\right) + \frac{1}{8}T_L^4.
\end{align*}
We now move to the right boundary $z_R$, for the Marshak wave problem we inscribe an outflow boundary condition, defined by
\begin{equation}
    I(z_R,\mu) =
    \left\{
        \begin{array}{ccc}
            I(z_R^-,\mu) & \text{if} & \mu > 0 \\
            \dfrac{T_0^4}{2} &  & \mu < 0
        \end{array}
    \right. 
\end{equation}
Now with the ansatz,
\begin{equation}
    I(z_R^-,\mu) = E_r(z_R^-)\rho(z_R^-,\mu) + \frac{3}{2}\mu F_R.
\end{equation}
Just as before we have the half-moment splitting $E_R=E_R^ ++E^-_R$ and $F_R=F^+_R+F_R^-$, with
\begin{equation}
    E_R^- = \int_0^1 I(z^-_R,\mu)\,d\mu, \qquad E_R^+ = \int_{-1}^0 I(z_R,\mu)\,d\mu,
\end{equation}
\begin{equation}
    F_R^- = \int_0^1 \mu\, I(z^-_R,\mu)\,d\mu, \qquad F_R^+ = \int_{-1}^0 \mu\, I(z_R,\mu)\,d\mu.
\end{equation}
Just by using the inscribed boundary conditions data, we can easily obtain $E_R^+ = T_{0}^4/2$ and $F_R^+ = -T_{0}^4/4$. Then we need to determine $E_R^-$ and $F_R^-$. If we define $\mathbb{K}=\int_{0}^1\rho(z_R^-,\mu)\,d\mu$ and $\mathbb{L}=\int_{0}^1\mu\rho(z_R^-,\mu)\,d\mu$. 
\begin{equation}
    F_R^- = E_r(z_R^-)\,\mathbb{L} + \frac{1}{2}F_R = E_r(z_R^-)\,\mathbb{L} + \frac{1}{2}\left(F_R^- - \frac{T_{0}^4}{4}\right),
\end{equation}
solving the above equation 
\begin{equation}
    F_R^- = 2E_r(z_R^-)\,\mathbb{L} - \frac{T_{0}^4}{4},
\end{equation}
so that
\begin{equation}
    F_R = F_R^-+F_R^{+} = 2E_r(z_R^-)\,\mathbb{L} - \frac{T_{0}^4}{2}.
\end{equation}
Finally,
\begin{align*}
    E_R &= \frac{T_{0}^4}{2} + E_r(z_R^-)\mathbb{K} + \frac{3}{2}F_R\int_0^1 \mu\,d\mu\\
        &= \frac{T_{0}^4}{2} + E_r(z_R^-)\,\mathbb{K} + \frac{3}{4}\left[2E_r(z_R^-)\,\mathbb{L} - \frac{T_{0}^4}{2}\right]\\
        &= E_r(z_R^-)\left(\mathbb{K} + \frac{3}{2}\mathbb{L}\right) + \frac{1}{8}T_{0}^4.
\end{align*}

The formulas for $\rho_L$ and $\rho_R$ are straightforward conclusions of the definitions. For $\mu>0$,

\begin{equation}
    \rho_L=\frac{I(z_L,\mu)-\frac{3}{2}\mu F_L}{E_L}=\frac{\frac{T_L^4}{2}-\frac{3}{2}\mu F_L}{E_L}=\frac{T_L^4-3\mu F_L}{2E_L}.
\end{equation}
and if $\mu<0$.
\begin{equation}
    \rho_R=\frac{I(z_R,\mu)-\frac{3}{2}\mu F_R}{E_R}=\frac{\frac{T_0^4}{2}-\frac{3}{2}\mu F_R}{E_R}=\frac{T_0^4-3\mu F_R}{2E_R}.
\end{equation}
For the directions copied from the interior, $\mu<0$ at $z_L$ and $\mu>0$ at $z_R$, the definition $\rho=(I-\frac32\mu F)/E_r$ evaluated with the boundary moments gives
\begin{equation*}
    \rho(z_L,\mu)=\frac{E_r(z_L^+)}{E_L}\rho(z_L^+,\mu)\quad(\mu<0),\qquad \rho(z_R,\mu)=\frac{E_r(z_R^-)}{E_R}\rho(z_R^-,\mu)\quad(\mu>0),
\end{equation*}
which guarantees $\langle1,\rho(z_{L,R},\cdot)\rangle_\mu=1$ and $\langle\mu,\rho(z_{L,R},\cdot)\rangle_\mu=0$, and that $\eddington_{L,R}=\langle\mu^2,I(z_{L,R},\cdot)\rangle_\mu/\langle1,I(z_{L,R},\cdot)\rangle_\mu$.
\subsection{Reflecting Boundary condition} \label{app:reflective_bc_derivation}

Now the reflecting boundary condition in the left end of the computational domain $[z_L,z_R]$. Specifically this is

\begin{equation}
    I(z_L,\mu) =
    \left\{
        \begin{array}{ccc}
            I(z_L^+,-\mu) &\text{if}  & \mu > 0\\
            \\
         I(z^+_L,\mu) & \text{if} & \mu < 0 
        \end{array}\right.
\end{equation}

It is straight forward to see that $F_L=0$,

\begin{align*}
F_L & = \int_{-1}^1 \mu I(z_L,\mu)\,d\mu\\    
    & = \int_{-1}^0 \mu I(z^+_L,\mu)\,d\mu+ \int_{0}^1 \mu I(z_L,\mu)\,d\mu\\ 
    & = \int_{-1}^0 \mu I(z^+_L,\mu)\,d\mu+ \int_{0}^1 \mu I(z^+_L,-\mu)\,d\mu\\
    &=0,
\end{align*}
The last line follows from a change variable $\omega=-\mu$ and the definition of the boundary condition. 

Now for $E_L$, just as before we det $I(z^+_L,\mu)=E_r(z^+_L)\rho(z^+_L,\mu)+\frac{3}{2}\mu F_L=E_r(z^+_L)\rho(z^+_L,\mu)$, then 

\begin{align*}
    E_L&=\int_{-1}^1I(z_L,\mu)\,d\mu\\
       &=\int_{-1}^0 I(z^+_L,\mu)\,d\mu+\int_{0}^1 I(z^+_L,-\mu)\,d\mu\\
       &=2\int_{-1}^0 I(z^+_L,\mu)\,d\mu\\
       &=2E_r(z^+_L)\mathbb{I}
\end{align*}
with $\mathbb{I}$ defined just as in the previous section. Finally if $\mu>0$, we simply define 

\begin{align*}
\rho_L&=\frac{I(z_L,\mu)-\frac{3}{2}\mu F_L}{E_L}\\
      &=I(z^+_L,-\mu)/E_L\\
      &=\frac{E_r(z^+_L)\rho(z^+_L,-\mu)}{2E_r(z_L^+)\mathbb{I}}\\
      &=\frac{\rho(z^+_L,-\mu)}{2\mathbb{I}},
\end{align*}
and, for $\mu<0$, $\rho(z_L,\mu)=\frac{E_r(z_L^+)}{E_L}\rho(z_L^+,\mu)=\frac{\rho(z_L^+,\mu)}{2\mathbb{I}}$, so that $\langle1,\rho(z_L,\cdot)\rangle_\mu=1$ and $\langle\mu,\rho(z_L,\cdot)\rangle_\mu=0$. The formulas for $z_R$ are obtained analogously.